\documentclass[twocolumn]{aastex7} 
\usepackage{float}
\begin{document}

\title{Investigating the Relationship Between Supernovae Types and Host Galaxy Morphology using Galaxy Zoo}

\author[0009-0006-5573-840X]{Keir Maloney}
\affiliation{David A. Dunlap Department of Astronomy \& Astrophysics, University of Toronto, 50 St. George Street, Toronto, ON, M5S 3H4, Canada}
\email{keir.maloney@mail.utoronto.ca}

\author[0000-0002-6851-9613]{Tobias G\'eron}
\affiliation{Dunlap Institute for Astronomy \& Astrophysics, University of Toronto, 50 St. George Street, Toronto, ON M5S 3H4, Canada}
\email{tobias.geron@utoronto.ca}

\author[0000-0002-9415-3766]{James K. Leung}
\affiliation{David A. Dunlap Department of Astronomy \& Astrophysics, University of Toronto, 50 St. George Street, Toronto, ON, M5S 3H4, Canada}
\affiliation{Dunlap Institute for Astronomy \& Astrophysics, University of Toronto, 50 St. George Street, Toronto, ON M5S 3H4, Canada}
\affiliation{Racah Institute of Physics, The Hebrew University of Jerusalem, Jerusalem 91904, Israel}
\email{-}

\author[0000-0001-7081-0082]{Maria R. Drout}
\affiliation{David A. Dunlap Department of Astronomy \& Astrophysics, University of Toronto, 50 St. George Street, Toronto, ON, M5S 3H4, Canada}
\email{-}

\author[0000-0002-4884-6756]{B. W. Holwerda}
\affiliation{Department of Physics and Astronomy, University of Louisville, Natural Science Building 102, Louisville, KY 40292, USA}
\email{benne.holwerda@gmail.com}

\author[0000-0003-0846-9578]{Karen Masters}
\affiliation{Department of Physics and Astronomy, Haverford College, 370 Lancaster Avenue, Ardmore, PA 19041, USA}
\email{klmasters@haverford.edu}

\shorttitle{The Relationship Between Supernovae Types and Host Galaxy Morphology}
\shortauthors{Maloney et al.}

\begin{abstract}
We investigate links between host galaxy morphology and supernovae (SNe) type distributions using Galaxy Zoo DESI classifications and a large population of SNe listed on the Transient Name Server. We create a volume-limited sample of 3,603 SNe matched to their host galaxies ($z < 0.05$) and compare the prevalence of type Ia SNe and core-collapse SNe (CC SNe) across multiple morphological classifications and global host properties. We find that CC SNe preferentially occur in `featured' (disk-like) galaxies, whereas type Ia SNe are more evenly distributed between smooth and featured systems. Among featured galaxies, we note that CC SNe occur more frequently in galaxies with spiral arms and smaller central bulges compared to type Ia SNe. The host galaxies of CC SNe also exhibit lower stellar masses and higher star formation rates (SFRs) than type Ia hosts. By contrast, morphological properties such as bar strength and spiral winding show little effect ($< 3 \sigma$) on relative SNe distributions. Additionally, we find that $7^{+1.0}_{-0.8}\%$ of CC SNe appear in quiescent populations. However, we note that the majority of quiescent CC host galaxies are highly featured and optically red, consistent with being `red spirals’. By contrast, only $0.4^{+0.4}_{-0.1}\%$ of CC SNe appear in quiescent elliptical galaxies. These results reinforce the close connection between CC progenitors and recent star formation, while demonstrating that galaxy morphology independently constrains SNe distributions beyond stellar mass and SFR alone. Such connections provide additional insight into SNe progenitor environments and host galaxy evolution.
\end{abstract}

\keywords{\uat{Supernovae}{1668}; \uat{Core-collapse supernovae}{304}; \uat{Type Ia supernovae}{1728}; \uat{Galaxy classification systems}{582}; \uat{Galaxy structure}{622}}

\section{Introduction}
\label{sec:1}

Supernova explosions (SNe) influence many areas of astrophysics. These explosions represent the endpoints of stellar life cycles. They synthesize and redistribute heavy elements (e.g., oxygen, silicon, iron) into the interstellar medium, providing the material from which future generations of stars and planets form \citep{2013ARA&A..51..457N, 2023A&ARv..31....1A}. Through the injection of turbulence, momentum, and thermal energy into their surroundings, SNe also regulate ongoing star-formation and drive feedback processes that shape the local environments of galaxies over generations of explosions \citep{2006AIPC..847..461P, 2008ChJAA...8..631W, 2011IAUS..270..309H, 2020SSRv..216...50C}. Together, these properties position SNe as a natural bridge between stellar-scale and galaxy-scale astrophysical processes.

Many different types of SNe exist, and their progenitor systems are expected to trace distinct stellar populations and environments. Core-collapse (CC) SNe represent the explosions of massive, short lived stars, and are therefore expected to trace recent star formation and star forming structures \citep{2012MNRAS.424.1372A, 2012ApJ...759..107K, 2017A&A...598A..50B}. Associated subclasses (e.g., types II, Ib, and Ic) are then linked to differences in progenitor composition and mass loss prior to explosion. Type II SNe retain at least a portion of their hydrogen-rich envelopes, distinguishing them from type Ib (hydrogen-stripped) and type Ic \citep[hydrogen and helium-stripped;][]{1997ARA&A..35..309F, 2009ARA&A..47...63S}. In contrast to CC SNe, type Ia SNe arise from the thermonuclear explosion of white dwarfs in binary pairs, which links them to a diverse array of progenitor channels, including older stellar populations \citep{1960ApJ...132..565H, 1973ApJ...186.1007W, 2014ARA&A..52..107M}. Type Ia subclasses such as the 91T-like (overluminous) and 91bg-like (underluminous) emphasize this diversity, with type Ia 91T-like SNe showing a preference for younger, more massive progenitor populations when compared to Ia 91bg-like SNe \citep{2020MNRAS.499.1424H}.

Because these explosions are influenced by the characteristics of their progenitor populations, which are in turn regulated by galaxy-scale processes, SNe and their observed characteristics can be used to probe the relationship between galaxies and the stars evolving within them. Previous work has already established strong links between SNe populations, their observable characteristics, and the global properties of their host galaxies, such as stellar mass, metallicity, and star formation rate \citep[SFR; e.g.,][]{2008ApJ...673..999P, Graur_2017, Graur2_2017, 2024MNRAS.533.3517Q, 2026ApJ...997...38N}. Progenitor-focused work has also shown that stellar mass loss history, chemical composition, and binary evolution pathways strongly influence the mechanics and properties of observed explosions \citep[e.g.,][]{2012PASA...29..447M, 2018ASSL..457....1C, 2025MNRAS.540.3094G}. 

Likewise, a substantial quantity of work has been done to investigate the relationship between SNe populations and host galaxy morphology. Early investigations established differences in SNe frequencies across Hubble morphological types, with type Ia SNe more commonly associated with less active systems compared to CC SNe, which are more strongly associated with actively star-forming galaxies. \citep{1991AJ....101..845V, 1991ARA&A..29..363V}. Subsequent work demonstrated that SNe rates vary with respect to host morphology, color, and stellar mass, and noted that late-type spirals and irregular galaxies generally exhibit higher SNe rates per unit stellar mass than early-type systems \citep{1997A&A...322..431C, 1999A&A...351..459C, 2005A&A...433..807M, 2011MNRAS.412.1473L}. Significant progress was made by \citet{2012A&A...544A..81H}, who established a foundation for subsequent investigations through the compilation of 3,876 SNe across 3,679 host galaxies. Using this catalog, \citet{2014MNRAS.444.2428H} found that early-type spirals host proportionally more type Ia SNe relative to CC SNe, and furthermore, that galaxy interactions and disturbances may also influence relative SNe frequencies.

Other studies have examined SNe distributions relative to individual morphological features, including spiral arms, bars, and central bulges \citep{Wang_1997, Hakobyan_2014, 2016MNRAS.456.2848H, 2016MNRAS.459.3130A}. In particular, bars have been found to significantly influence the radial distributions of CC SNe in early-type spirals, while type Ia SNe show no comparable dependence \citep{2016MNRAS.456.2848H}. Similarly, approximately 88$\%$ of type II SNe were found to occur within spiral arms compared to only 66$\%$ of type Ia SNe \citep{2016MNRAS.459.3130A}. CC SNe have also been shown to be approximately twice as concentrated toward galactic disk mid-planes as type Ia SNe, which is consistent with established differences in the ages of their progenitor populations \citep{2017MNRAS.471.1390H}. Beyond spatial distribution, host morphology has also been linked to observable SNe characteristics, including differences in the properties of type Ia light-curves across early and late-type hosts and between individual type Ia subclasses \citep{2003MNRAS.340.1057S, 2020MNRAS.499.1424H}. While these studies collectively demonstrate that host morphology is linked to both the demographics and observable characteristics of SNe, comparatively fewer studies have explored these relationships using detailed morphological classifications across large, statistically significant samples.

This gap is particularly important because morphological structures such as spiral arms, bars, and central bulges are known to regulate gas transport, star formation activity, and local stellar populations within galaxies over cosmic time \citep{1998ARA&A..36..189K, 2014MNRAS.441..599B, 2019A&A...631A..51P, 2021MNRAS.507.4389G, 2022MNRAS.515.3875P, 2024ApJ...973..129G}. As a result, these structures are also considered to be involved in processes of galaxy evolution and quenching. Because these processes can involve gradual changes in global size, morphology, and star-formation activity over cosmic timescales \citep{2004ApJ...600..681B, 2004ARA&A..42..603K}, galaxies can be categorized according to their star-formation activity and color. Galaxies in the `blue cloud' are actively star-forming and have blue optical colors. By contrast, galaxies in the `red sequence' are typically larger and quiescent (i.e., not actively star forming) and tend to have more elliptical shapes than their star-forming counterparts. Representing a transitionary stage between the two, galaxies in the `green valley' are typically experiencing a decline in star-formation activity (i.e. quenching) \citep{2014MNRAS.440..889S, 2015MNRAS.450..435S, 2017MNRAS.469.3670S, 2018MNRAS.477.4116K}. Since the progenitor channels of specific SNe populations (e.g., CC SNe) are strongly dependent on recent star formation, host galaxy morphology and by extension, host evolutionary state, may play a significant role in shaping SNe distributions and explosion rates.

Despite these established relationships, previous investigations have generally been limited by smaller samples of only tens to hundreds of SNe, particularly when examining rare SNe subclasses. Furthermore, even in studies with samples numbering thousands of SNe, such as \cite{2012A&A...544A..81H}, the use of comparatively older, more shallow galaxy imaging surveys restricted previous work to simple classifications and visible, well-defined morphological features. Without larger sample sizes and deeper surveys to distinguish structural features such as bars, central bulges, and spiral arms at a high resolution, statistically significant comparisons between SNe subclasses and detailed host galaxy morphology remain limited.

In this work, we address these limitations by combining a large population of SNe listed on the Transient Name Server (TNS\footnote{\url{https://www.wis-tns.org/}}) with the Galaxy Zoo DESI morphology catalog \citep{2023MNRAS.526.4768W}. The TNS is currently the largest public aggregation of officially reported astronomical transient events, while Galaxy Zoo DESI provides detailed morphological classifications for millions of galaxies imaged by the DESI Legacy Imaging Surveys \citep{2019AJ....157..168D}. Throughout this study, we will utilize these catalogs to perform a statistically significant analysis of SNe distribution with respect to host galaxy morphology across thousands of matched systems and various SNe classes. This work is meant as a complementary analysis to the aforementioned work comparing SNe properties as a function of host morphology, stellar mass, SFR, and metallicity. It provides a foundation for more comprehensive studies on the relationship between SNe populations and detailed host galaxy morphology, particularly with the advent of the Rubin LSST and other wide-field, deep surveys. More specifically, these datasets will enable future studies to leverage segmentation masks to perform spatially resolved investigations into the relationship between SNe type distributions and specific galaxy morphologies. Such a connection between stellar endpoints and the environments in which these explosions occur would strengthen our ability to study and predict processes of feedback-driven evolution across both astronomical scales. 

This paper will proceed as follows: in Section~\ref{sec:2}, we will discuss the data utilized and the methods employed. Our results will be presented in Section~\ref{sec:3} and discussed in Section~\ref{sec:4}. Finally, conclusions will be summarized in Section~\ref{sec:5}. We assume a standard flat $\Lambda$CDM cosmological model consistent with the Planck 2018 results where necessary, with $H_0 = 67.4\,\mathrm{km\,s^{-1}\,Mpc^{-1}}$, $\Omega_m = 0.315$, and $\Omega_\Lambda = 0.685$ \citep{2020A&A...641A...6P}, implemented with \texttt{Astropy} \citep{astropy_2013, astropy_2018, astropy_2022}.

\section{Data and Methods}
\label{sec:2}
This work combines a number of complementary datasets: Galaxy Zoo (Section~\ref{sec:2.1}), the Transient Name Server (TNS; Section~\ref{sec:2.2}), and the MPA-JHU catalog (Section~\ref{sec:2.3}).

\subsection{Galaxy Zoo}
\label{sec:2.1}

\begin{figure}[t]  
\centering
\includegraphics[width=0.47\textwidth]{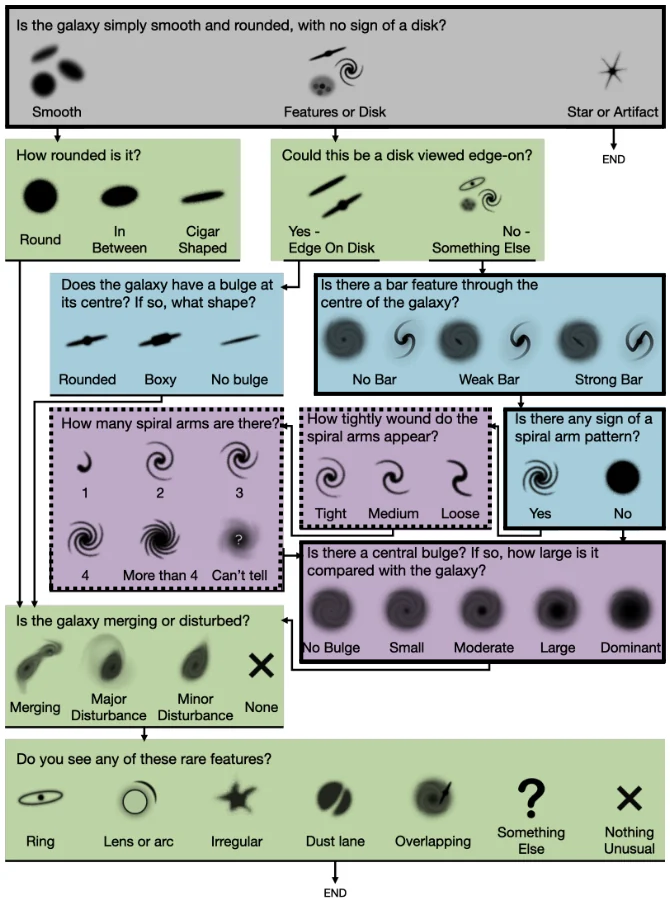}
\caption{Galaxy Zoo's classification decision tree, taken and adapted from \citet{Walmsley_2022}. Beginning with differences in general shape and configuration, independent users move down the decision tree based on each previous vote, eventually classifying their galaxy of interest according to its visually significant features. The morphological features considered in the main body of analysis are outlined in solid black borders and include: general shape (i.e. smooth versus featured), the presence of spiral arms, the presence and size of the central bulge, and the presence and properties of any bars. Some morphological features are discussed in the appendices, including spiral winding characteristics (i.e. tightly wound arms versus loosely wound arms), and spiral arm count. These features have been outlined in dashed black borders.}
\label{fig:1}
\end{figure}

Galaxy Zoo DESI \citep{2023MNRAS.526.4768W} provides morphological classifications for $\sim$8.7 million galaxies imaged by the DESI Legacy Imaging Surveys \citep{2019AJ....157..168D}. In contrast to more conventional morphological classification schemes, such as the Hubble sequence, which primarily categorize galaxies according to their general morphology (e.g., elliptical, lenticular, or spiral; \citealt{1926ApJ....64..321H}), the Galaxy Zoo decision-tree framework facilitates more specific characterization of the individual structural features within these galaxies. The ability to distinguish properties such as bulge shape and prominence, bar strength, and spiral-arm characteristics among others is particularly relevant to our analysis, as galaxies sharing the same morphological types may exhibit substantially different structural properties that may be influencing their respective SNe populations in turn. Classifications were first performed by independent volunteers who assigned visual features to imaged galaxies using a decision-tree framework. The first node along this decision tree differentiates smooth galaxies from featured galaxies. If the galaxy is featured, further `featured' specific questions are presented, which include inquiries about the number of spiral arms, presence of a bulge, and strength of the bar. Please refer to \citet{Walmsley_2022} and Figure~\ref{fig:1} for the full decision-tree. The aforementioned classifications were then utilized to train \texttt{Zoobot}, a machine-learning model discussed in \cite{2023MNRAS.526.4768W}. \texttt{Zoobot} provides vote fractions that represent the fraction of individuals that would have voted for each morphological feature for every node along the decision-tree. Throughout this work, we utilize the automated vote fractions produced by \texttt{Zoobot} to assign features to each of the galaxies in our sample. 

More specifically, morphological trends were investigated by following the decision-tree from Galaxy Zoo DESI, as visualized in \citet{Walmsley_2022} and Figure~\ref{fig:1}, sequentially. Because the decision tree branches into divergent pathways, our sample had to be limited for analysis down each unique branch of classification (e.g., the featured vs.\ smooth branches). At every node along the Galaxy Zoo decision tree, each SNe host galaxy was assigned a specific morphology (e.g., unbarred, weakly barred, or strongly barred) according to the answer with the higher vote fraction as provided by \texttt{Zoobot}. 

\subsection{Transient Name Server}
\label{sec:2.2}

We obtained data on transient events from the TNS\footnote{\url{https://www.wis-tns.org/}}, which compiles events such as gamma-ray bursts (GRBs), fast radio bursts (FRBs), tidal disruption events (TDEs), and supernovae (SNe) from numerous professional and amateur surveys. Major contributors include the Panoramic Survey Telescope and Rapid Response System (Pan-STARRS; \citealt{2016arXiv161205560C}), the Zwicky Transient Facility (ZTF; \citealt{2019PASP..131a8002B}), the Asteroid Terrestrial impact Last Alert System (ATLAS; \citealt{2018PASP..130f4505T}), and the Rubin Legacy Survey of Space and Time (LSST; \citealt{2019ApJ...873..111I}) via its brokers such as Automatic Learning for the Rapid Classification of Events (ALeRCE; \citealt{2021AJ....161..141S}). As of 30 July 2025, the TNS has aggregated 169,614 classified transient events in total, including 17,294 classified SNe. Of those publicly classified events, $>94\%$ can be attributed to 16 blind (wide-field) surveys, including those listed above, thereby mitigating potential biases associated with targeted SNe surveys. To ensure statistical robustness, we only include SNe classes with sufficiently high counts ($>30$) within the TNS database. This includes types Ia, Ib, Ic, II, Ia-91T, Ia-91bg, IIn, IIb, IIp, and Ic-BL. Less specific classifications within the TNS database such as `Ibc' (denoting either a type Ib or type Ic SNe) are not included in this analysis\footnote{Distinguishing between certain CC SNe subtypes, particularly Ib, Ic, and IIb, can be challenging due to similarities in their spectroscopic features and associated classification ambiguities. However, since we find no statistically significant differences between the distributions of types Ib, Ic and IIb SNe, potential misclassifications between these subtypes are unlikely to meaningfully affect our results.}. While the analysis associated with types Ia, Ib, Ic, II, Ia-91T, and Ia-91bg is presented in the main text of this paper, the analysis associated with types IIn, IIb, IIp, and Ic-BL is presented in Appendices~\ref{app:B} and ~\ref{app:C}. It is also important to note that SNe classifications are occasionally updated within the TNS database, which can introduce `duplicate' SNe in our sample (same coordinates, different classification). In order to avoid these duplicates, we choose the classification that has been produced most recently. These SNe are matched to their host galaxies based on their coordinates, as described in Section~\ref{sec:2.4}.

\subsection{MPA-JHU Catalog}
\label{sec:2.3}

The galaxies in Galaxy Zoo DESI were also cross-matched with the MPA-JHU catalog to obtain estimated stellar masses and SFRs, which are based on Sloan Digital Sky Survey (SDSS) spectroscopy and photometry \citep{2003MNRAS.341...33K,2004MNRAS.351.1151B}. The matching process was done on coordinates with a 2 arcsec threshold using the \texttt{coordinate\_matching}\footnote{\url{https://github.com/tobiasgeron/coordinate_matching}} package. MPA-JHU stellar masses were estimated by comparing observed spectral features, including the \(D_n4000\) break and Balmer absorption index \(H\delta_A\), with stellar population synthesis models spanning a variety of star formation histories. These constraints were used to infer galaxy mass-to-light ratios \((M_\star/L)\), which were then utilized alongside SDSS broadband photometry to derive total stellar masses \citep{2003MNRAS.341...33K}. 

The star formation rates in MPA-JHU were estimated from dust-corrected nebular emission lines, particularly \(H\alpha\), using photo-ionization models from \citet{2001MNRAS.323..887C} to constrain ionization conditions, metallicity, and attenuation \citep{2004MNRAS.351.1151B}. Because the SDSS spectroscopic fiber  subtends \(3^{\prime\prime}\) on the sky, these spectroscopic SFRs are only estimated for the central regions of each galaxy. To obtain global SFRs, aperture corrections were applied using the galaxy photometry outside the fiber, which allowed the central spectroscopic measurements to be extrapolated to the full galaxy \citep{2004MNRAS.351.1151B}. For galaxies with weak emission lines or significant AGN activity, SFRs were instead inferred using correlations between specific star formation rate (sSFR) and the \(D_n4000\) spectral index \citep{2004MNRAS.351.1151B}.

\subsection{Sample Selection}
\label{sec:2.4}
SNe from the TNS were matched to candidate host galaxies from Galaxy Zoo DESI using sky coordinates. Angular separations between every SNe and galaxy were computed from right ascension and declination using spherical geometry (via \texttt{SkyCoord} from \texttt{Astropy}; \citealt{astropy_2013}). The nearest galaxy for each event was assigned as its temporary host.

\begin{figure*}[t]
\centering
\includegraphics[width=1.0\textwidth]{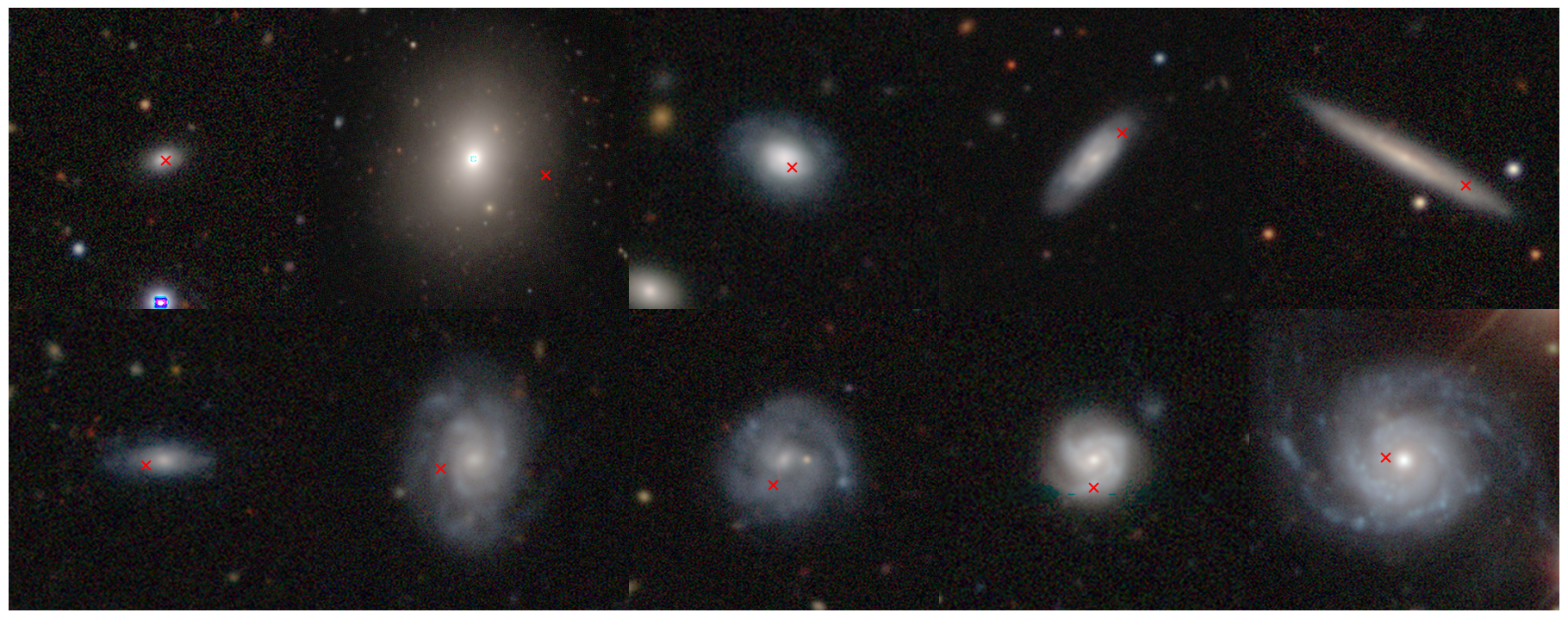}
\caption{Images from the DESI survey of 10 host galaxies matched to SNe in our sample. Images are $grz$ composite cutouts spanning $63.6^{\prime\prime} \times 63.6^{\prime\prime}$ (with the 2nd image zoomed-out to $127.2^{\prime\prime} \times 127.2^{\prime\prime}$), and are marked with the positions of their matched SNe (red crosses). The figure illustrates the diversity of host morphologies and SNe distance to host center within our sample.}
\label{fig:2}
\end{figure*}

To limit the number of chance matches, SNe-galaxy pairs were removed from the sample if the SNe occurred outside a projected separation of $2.5 \times R_{\rm host}$, where $R_{\rm host}$ is the $50\%$ Petrosian radius of the galaxy (as calculated by \citealt{2023MNRAS.526.4768W}). This adaptive limit allows us to account for variations in galaxy size across our sample and ensures that SNe are physically associated with host galaxy candidates. The resulting sample contained 8,948 SNe paired with their host galaxies, 10 of which are shown in Figure~\ref{fig:2} to illustrate the diversity of host morphologies and SNe radial distributions that exist in our sample.

\begin{figure}[t]  
\centering
\includegraphics[width=0.47\textwidth]{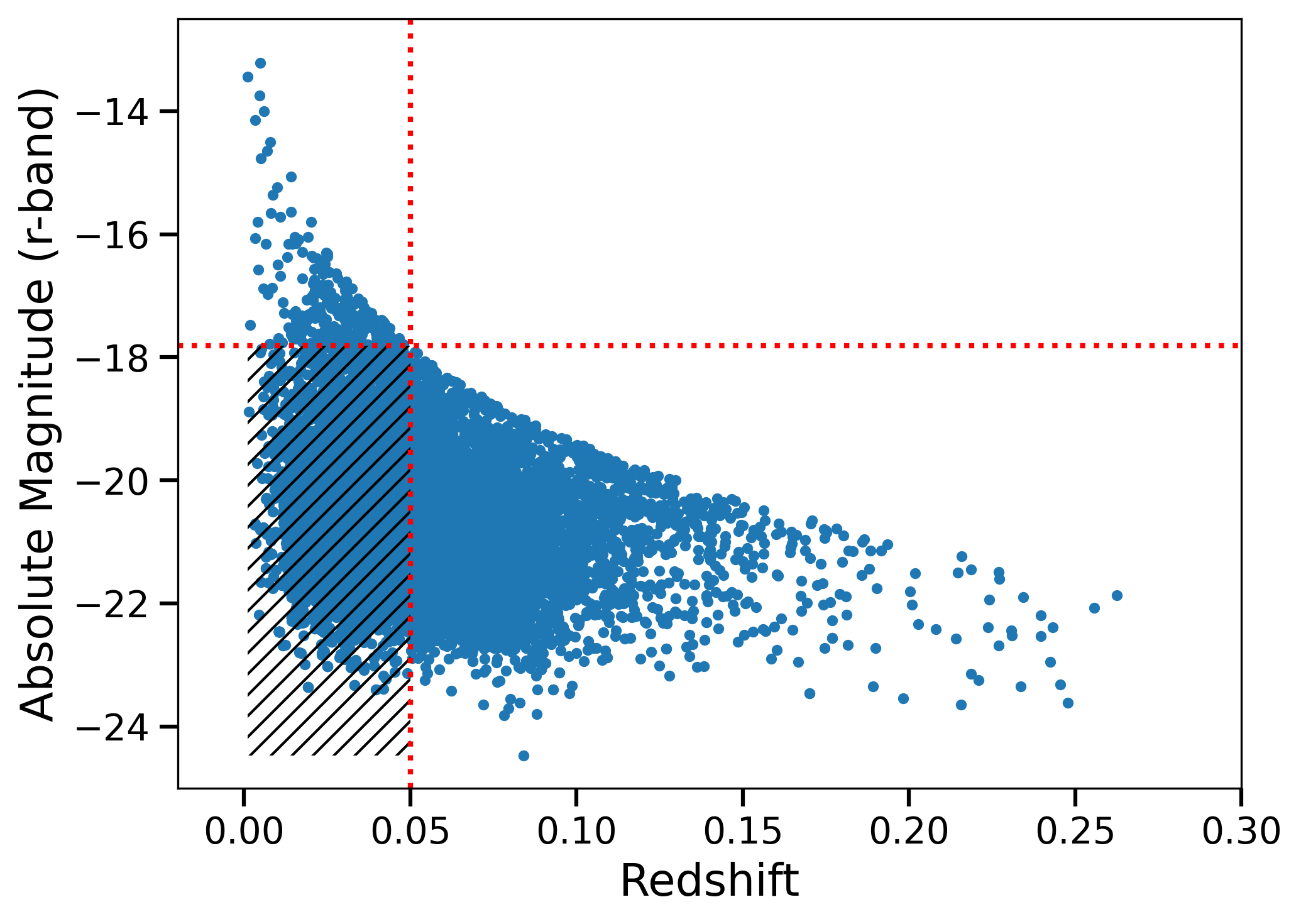}
\caption{The distribution of our sample of SNe matched to their host galaxies ($n=8,948$) in redshift-absolute magnitude space. The volume-limited sample of 3,603 pairs is indicated by the hatched region in the lower-left of the plot and outlined by the red dotted lines at $z = 0.05$ and $M_r = -17.81$. This absolute magnitude limit is defined by the faintest object observable at that redshift limit, given an apparent magnitude limit of $m_r = 19$. These limits ensure uniform and complete sampling within the defined volume, which mitigates biases introduced by magnitude limits at larger distances (evident in the shape of the overall distribution).}
\label{fig:3}
\end{figure}

To mitigate observational biases, which include the limited detection of faint and distant galaxies and SNe, we constructed a volume-limited sample using our sample of 8,948 SNe matched to their host galaxies. We imposed a single redshift cut of $z < 0.05$ and an absolute magnitude threshold that corresponds to the faintest galaxy observable at this redshift limit ($M_r < -17.81$). This ensures that all retained host galaxies are detectable across the sampled volume, as shown in Figure~\ref{fig:3}. 

However, we do not impose additional brightness-based selection criteria on the SNe themselves, as the majority of the SNe in our sample originate from blind surveys (see Section~\ref{sec:2.2}), which mitigate possible observational biases associated with targeted discovery strategies. Additionally, studies such as \cite{2012ApJ...759..107K} indicate that their principal results were largely independent of the survey strategy utilized (i.e., blind versus targeted) supporting the use of heterogeneous SNe samples when investigating and comparing their host galaxy properties at low redshifts. Furthermore, \citet{2012ApJ...759..107K} find an upper detection limit of $z = 0.056$ for PTF and $z=0.08$ for SDSS for the SNe in their sample (see their Section 3.9). These limits are defined as the redshifts where the detection efficiency falls below 50\%, assuming a mean absolute SN magnitude of -16 mag. Because our sample is restricted to $z < 0.05$ and most of our sample comes from untargeted surveys that reach fainter magnitudes than PTF, we believe that we can avoid imposing an additional brightness threshold on the SNe without significantly biasing the results presented in this work. 

In terms of the stellar mass distribution of the resulting host galaxy sample, the faintest galaxy satisfying our magnitude threshold has a stellar mass of $\sim$ $4.3 \times 10^8M_\odot$. The resulting sample of host galaxies has an average stellar mass of $\sim$ $2.7 \times 10^{10}M_\odot$, while its 90$^{\textrm{th}}$ percentile stellar mass is $\sim$ $7.3 \times 10^{10}M_\odot$. After cleaning, which included the removal of low count SNe subclasses and any duplicate pairs (see Section~\ref{sec:2.2}), our final sample contained 3,603 SNe matched to their host galaxies. The full breakdown of SNe counts across both broader classifications and relevant subtypes in our volume-limited sample has been provided in Table~\ref{tab:1}. 

\begin{table}[t]
\centering
\small

\begin{tabular}{lcc}
\hline
Type & Subtype & Count \\
\hline
Ia & Total & 1980 \\
   & 91T-like & 72 \\
   & 91bg-like & 41 \\
\hline
II & Total & 1269 \\
   & IIn & 89 \\
   & IIb & 107 \\
   & IIp & 113 \\
\hline
Ib & Total & 163 \\
\hline
Ic & Total & 191 \\
   & Ic-BL & 36 \\
\hline
\end{tabular}

\caption{Breakdown of supernova types and selected subtype counts within the volume-limited sample (3,603 SNe-host pairs). Main SNe types are listed on the left (i.e., Ia, II, Ib and Ic). Specific subtypes (i.e., Ia 91T-like, Ia 91bg-like, IIn, IIb, IIp, and Ic-BL) have been selected due to sufficiently high sample size within the TNS database.}

\label{tab:1}

\end{table}

\begin{figure}[t]  
\centering
\includegraphics[width=0.47\textwidth]{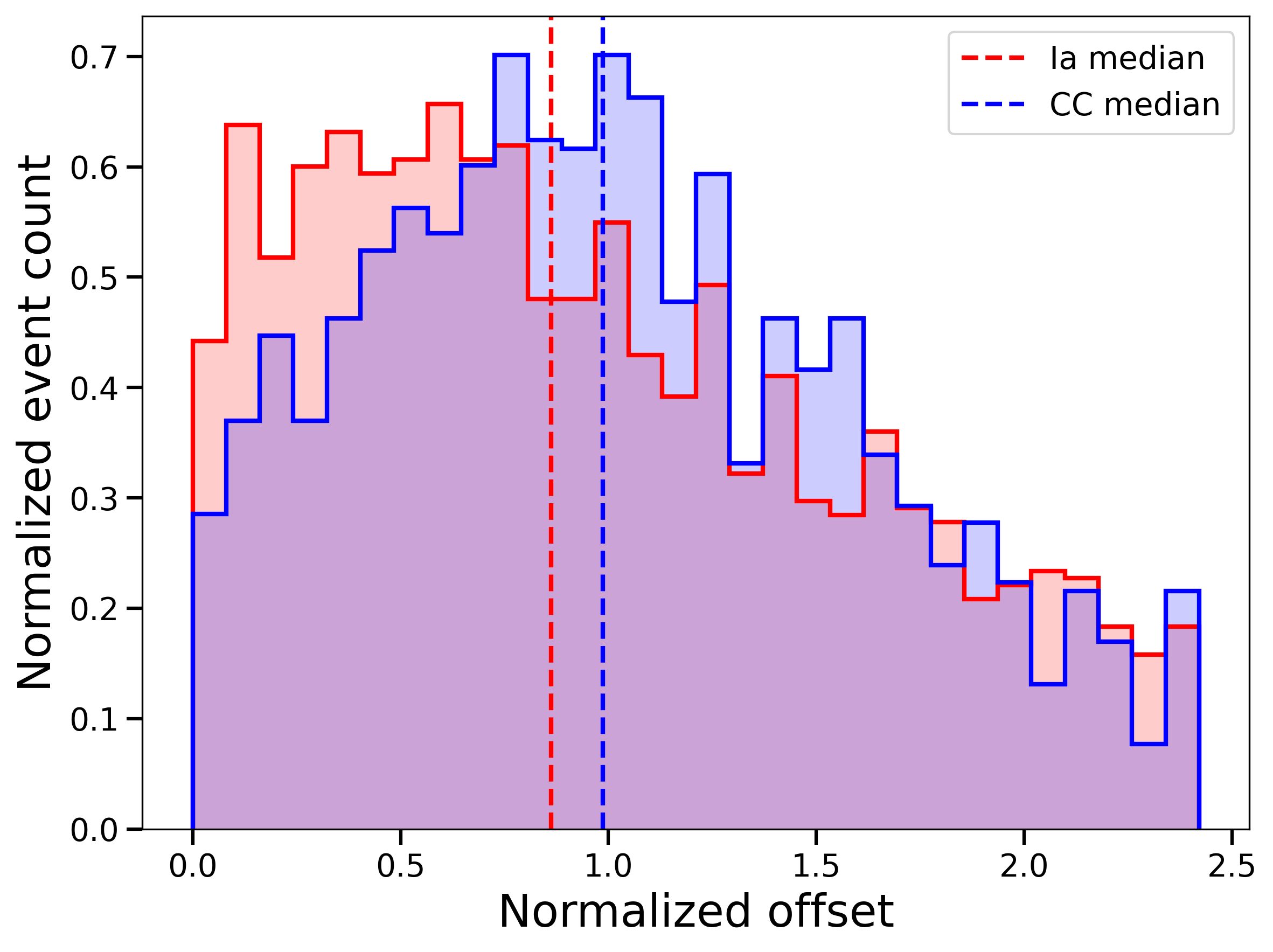}
\caption{Normalized histograms comparing the number of SNe found at a given angular separation (Normalized offset; $\frac{\Delta \theta}{R_{\rm host}}$) between type Ia (blue) and CC SNe host galaxies (red). The median values for both distributions are plotted as dotted lines in their respective colors. This plot was generated using our volume-limited sample. The histogram shows a significant ($> 3\sigma$) difference between the median host-center separation (normalized offset) of type Ia and CC SNe, with CC SNe preferentially occurring farther from host center than type Ia SNe.}  
\label{fig:4}
\end{figure}

The distribution of the distance to the center of the host galaxy normalized by the size of the host (estimated 50\% Petrosian radius taken from \citealt{Walmsley_2022}) is shown in Figure~\ref{fig:4} for type Ia and CC SNe. We observe that CC SNe tend to be distributed farther from host center, with a median value of 0.9863 $\frac{\Delta \theta}{R_{\rm host}}$ compared to Ia (0.8616 $\frac{\Delta \theta}{R_{\rm host}}$). A two-sample Anderson-Darling test indicates that the difference is $> 3.29\sigma$ significant. These results are consistent with those of \citet{2016MNRAS.456.2848H}, who report slightly larger normalized radii for CC SNe relative to type Ia SNe, but inconsistent with the findings of \citet{2008Ap.....51...69H} and \citet{2017ewas.confE.449K}, which indicate respectively that CC SNe tend to be more centrally concentrated in spiral hosts, and that there are no statistically significant differences between the radial distributions of type Ia and CC SNe across spiral host galaxies. See Section~\ref{sec:4.2} for further discussion. 

\section{Results}
\label{sec:3}

\subsection{Differences in the morphology of type Ia and core-collapse SNe host galaxies}
\label{sec:3.1}

\begin{figure}[t]  
\centering
\includegraphics[width=0.47\textwidth]{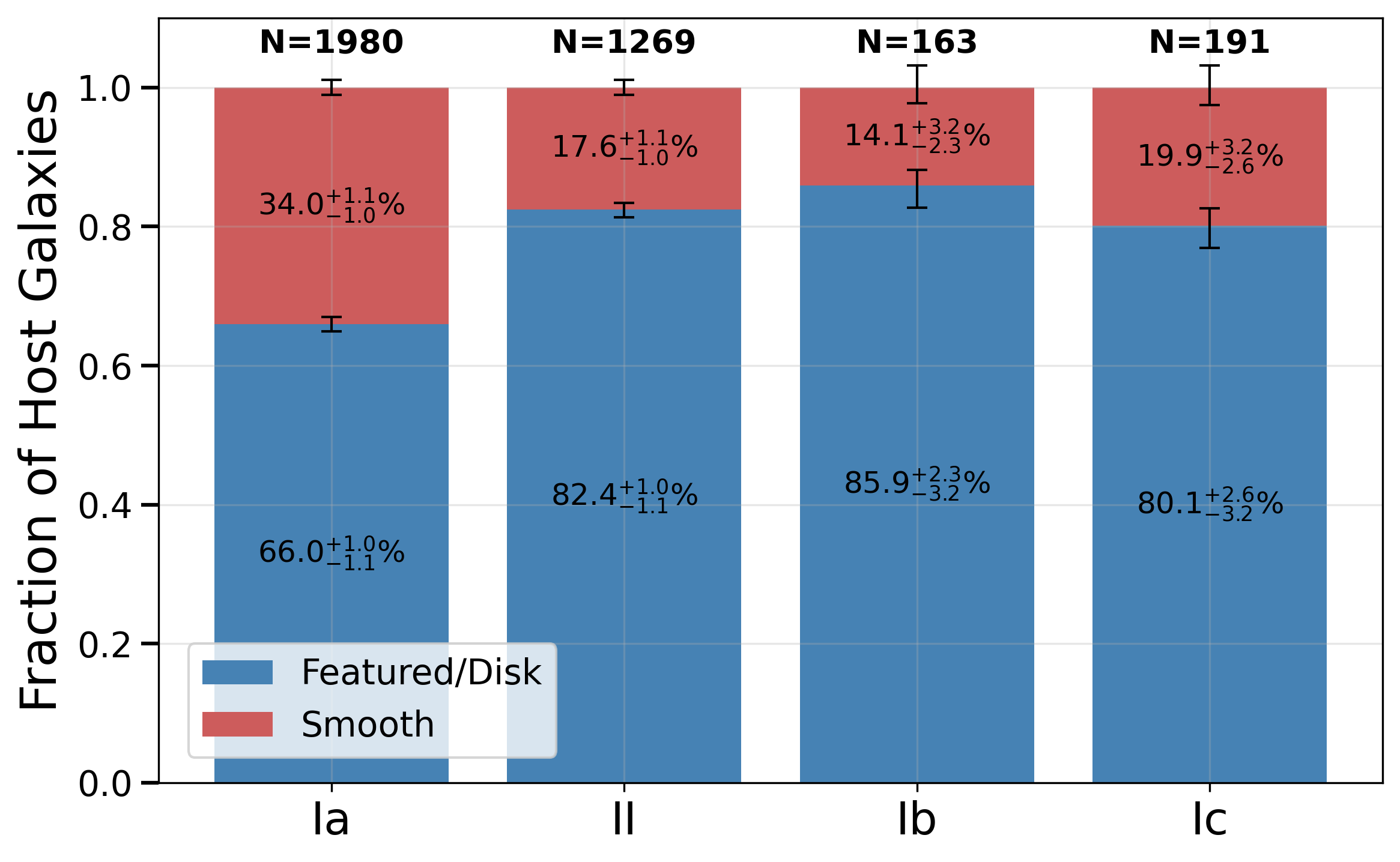}
\caption{Stacked histogram displaying the proportion of featured vs. smooth host galaxies (blue and red, respectively) obtained by aggregating Galaxy Zoo DESI vote fractions \citep{2023MNRAS.526.4768W}. Proportions are shown for the hosts galaxies of different SNe types (II, Ia, Ib, Ic, left to right). Percentages are displayed on each segment along with their upper and lower errors, estimated using the beta-distribution quantile method \citep{2011PASA...28..128C} and displayed as error bars. Total counts (SNe matched to their host galaxies) for each group are listed at the top of the plot. This plot was generated using our volume-limited sample of 3,603 SNe matched to their host galaxies. The histogram shows significant ($> 4\sigma$) differences between the smooth/featured proportions associated with type Ia and CC SNe (type II, Ib, and Ic).}  
\label{fig:5}
\end{figure}

We first compare type Ia SNe to type II, Ib, and Ic SNe (i.e., CC SNe). We plotted stacked histograms for each type and node along the aforementioned decision tree (see Sections~\ref{sec:2.1} and ~\ref{sec:3.3}). The first stacked histogram is shown in Figure~\ref{fig:5}, where we plot the proportion of host galaxies that are either featured or smooth for each of the aforementioned SNe types. As visualized in Figure~\ref{fig:5}, our results indicate that CC SNe tend to occur in a significantly higher fraction of `featured' galaxies than type Ia SNe. More specifically, the type Ia `featured' fraction ($66.0^{+1.0}_{-1.1}\%$) differs substantially from the type II `featured' fraction ($82.4^{+1.0}_{-1.1}\%$), and the type Ib and type Ic `featured' fractions ($85.9^{+2.3}_{-3.2}\%$ and $80.1^{+2.6}_{-3.2}\%$ respectively). The observed differences in these morphology fractions are statistically significant ($>5\sigma$, $>5\sigma$, and $\sigma = 4.17$ respectively) based on Monte Carlo Beta-distribution quantile tests \citep{2011PASA...28..128C}. These results are consistent with those produced by studies such as \citet{2012A&A...544A..81H, 2013ApJ...778..167F, 2014MNRAS.444.2428H}, which report that CC SNe preferentially occur in later-type spiral galaxies, while type Ia SNe exhibit a greater association with earlier-type systems.

\begin{figure}[t]  
\centering
\includegraphics[width=0.47\textwidth]{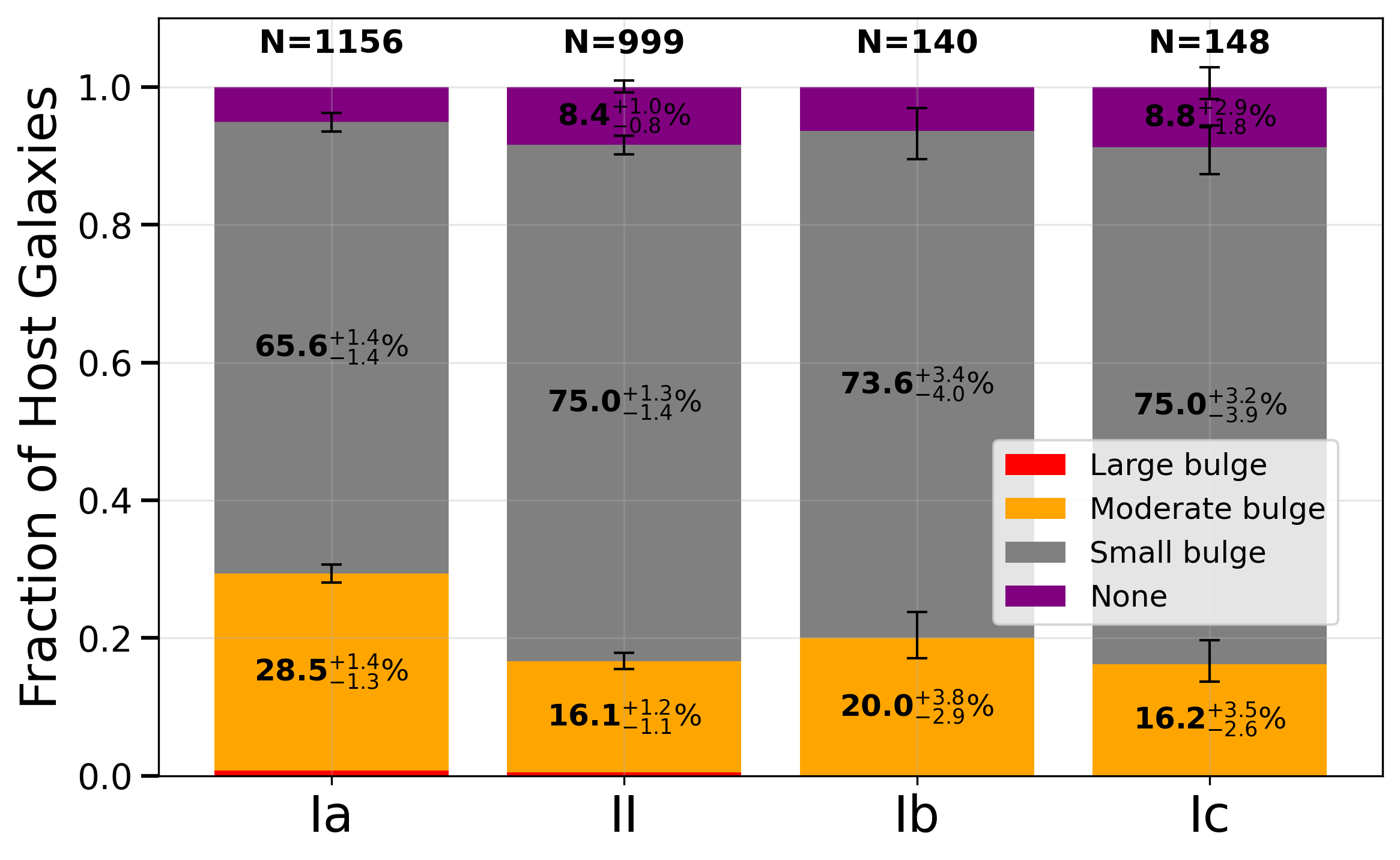}
\caption{Stacked histogram displaying the proportion of galaxies with small, moderate, large, or no central bulge (gray, purple, orange, and red stacks respectively) obtained by aggregating Galaxy Zoo DESI vote fractions \citep{2023MNRAS.526.4768W}. Proportions are shown for the hosts galaxies of different SNe types (II, Ia, Ib, Ic, left to right). This plot was generated using the subset of 2,443 event-galaxy pairs defined as the `featured, not-edge on' members of the original volume-limited sample (see Section~\ref{sec:2.1}). In order to reduce visual clutter, we have decided not to show proportions, upper and lower error values, and associated error bars for stacks that represent less than $6.5\%$ of the total votes in an SNe type. We observe a significant ($> 4\sigma$) difference between central bulge size preferences between type Ia and type II hosts, with type Ia hosts displaying larger central bulges on average.}
\label{fig:6}
\end{figure}

CC SNe were also found to occur preferentially in galaxies with a small central bulge compared to type Ia, as shown in Figure~\ref{fig:6}. Specifically, we note a higher fraction of type II SNe hosts with a small central bulge compared to type Ia hosts ($75.0^{+1.3}_{-1.4}\%$ and $65.6^{+1.4}_{-1.4}\%$ respectively). We also note a lower proportion of type II SNe occurring in galaxies with a moderate central bulge compared to type Ia SNe ($16.1^{+1.2}_{-1.1}\%$ and $28.5^{+1.4}_{-1.3}\%$ respectively). Observed differences in these fractions are statistically significant, with $\sigma = 4.57$. However, while both the type Ib and type Ic central bulge fractions were very similar to the type II fraction, statistical significance did not exceed $3\sigma$, likely due to low sample sizes. These findings are consistent with previous studies such as \citet{2012A&A...544A..81H, 2014MNRAS.444.2428H}, which demonstrate that type Ia SNe, in comparison to CC SNe, preferentially occur in earlier-type spiral galaxies, which typically host more prominent central bulges.  Furthermore, spatially resolved analyses have found that type Ia SNe hosts exhibit more prominent central bulge components compared to control galaxies \citep{zhang2021}, whereas specific CC subtypes (e.g., type Ic SNe) have been shown to preferentially occur in spiral galaxies with smaller central bulge components \citep{2008ApJ...687.1201K}.

\begin{figure}[t]  
\centering
\includegraphics[width=0.47\textwidth]{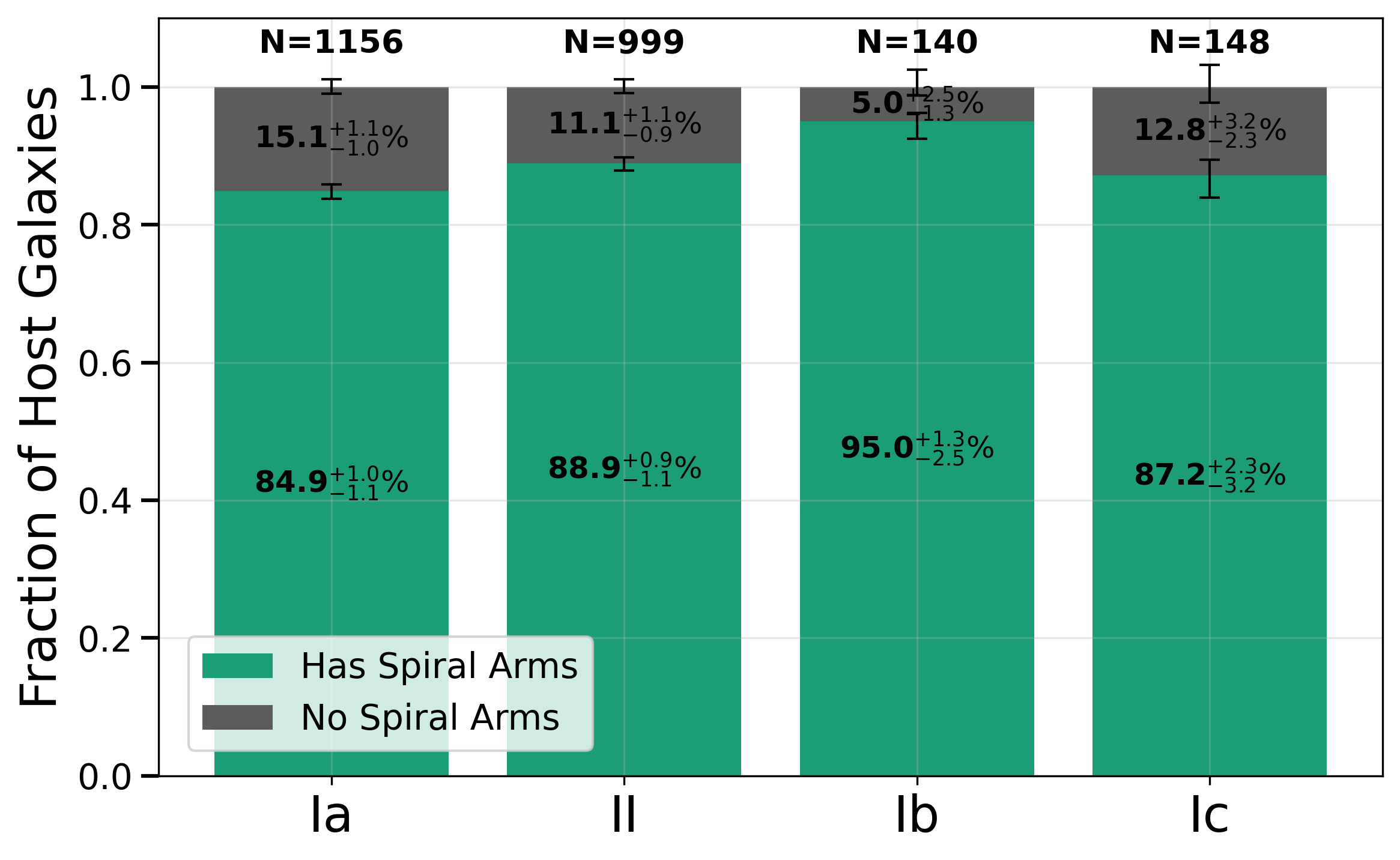}
\caption{Stacked histogram displaying the proportion of spiral to non-spiral galaxies (turquoise and dark gray stacks respectively) obtained by aggregating Galaxy Zoo DESI vote fractions \citep{2023MNRAS.526.4768W}. Proportions are shown for the hosts galaxies of different SNe types (II, Ia, Ib, Ic, left to right). This plot was generated using the subset of 2,443 event-galaxy pairs defined as the `featured, not-edge on' members of the original volume-limited sample (see Section~\ref{sec:2.1}). We note a slight, statistically significant ($>3 \sigma$) difference between the proportions of spiral and non-spiral hosts across type Ia and Ib SNe, with type Ib SNe occurring slightly more often in spiral hosts when compared to type Ia SNe.} 
\label{fig:7}
\end{figure}

We also find that a slightly greater proportion of CC SNe may occur in spiral galaxies compared to type Ia SNe (see Figure~\ref{fig:7}). We find that a greater proportion of type II and type Ib SNe occur in spiral galaxies compared to Ia SNe ($88.9^{+0.9}_{-1.1}\%$, $95.0^{+1.3}_{-2.5}\%$, and $84.9^{+1.0}_{-1.1}\%$ respectively. While the observed difference between the type Ia and type Ib fractions are statistically significant ($\sigma = 3.48$), the difference between the type Ia and type II fractions are not ($\sigma = 2.75$). These results are supported by evidence presented in studies like \citet{1991AJ....101..845V, 1991ARA&A..29..363V, 2014MNRAS.444.2428H}, where it is noted that CC SNe preferentially occur in late-type spirals when compared to type Ia SNe. We also investigate the role of the host spiral winding and spiral arm count in regulating the distribution of different types of SNe in Appendix~\ref{app:A}.

\begin{figure}[t]  
\centering
\includegraphics[width=0.47\textwidth]{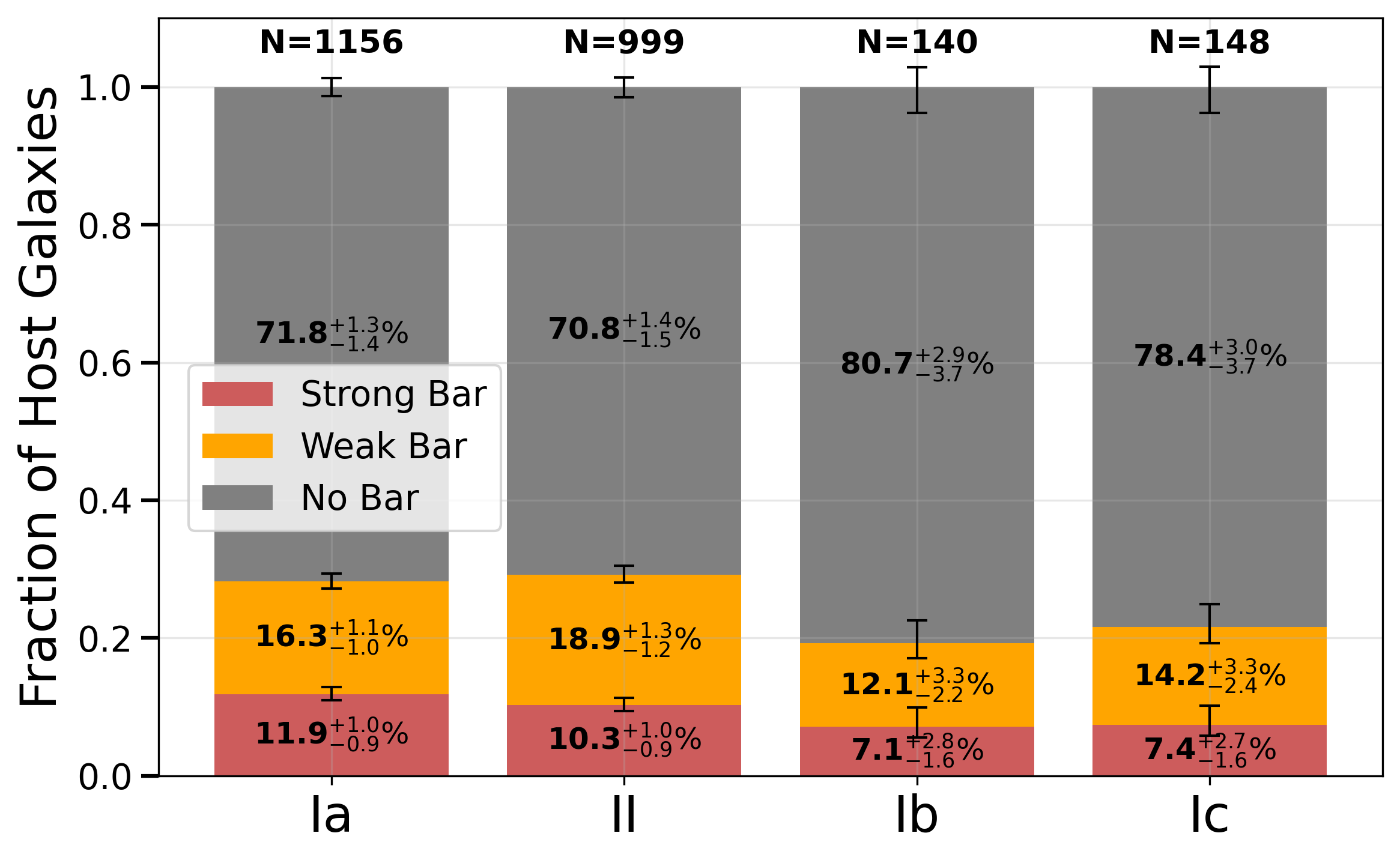}
\caption{Stacked histogram displaying the proportion of strongly barred, weakly barred, and unbarred galaxies (red, orange and gray stacks respectively) obtained by aggregating Galaxy Zoo DESI vote fractions \citep{2023MNRAS.526.4768W}. Proportions are shown for the hosts galaxies of different SNe types (II, Ia, Ib, Ic, left to right). This plot was generated using the subset of 2,443 event-galaxy pairs defined as the `featured, not-edge on' members of the original volume-limited sample (see Section~\ref{sec:2.1}). No significant differences are noted between barred proportions and SNe distributions.}
\label{fig:8}
\end{figure}

We observe that `barred' morphologies appear to have minimal effects on SNe distributions. Visualized in Figure~\ref{fig:8}, the difference in the proportions of barred (strong/weak) to unbarred host galaxies is not statistically significant ($>3 \sigma$) across different SNe types. Likewise, SNe distributions do not seem to differ significantly ($>3 \sigma$) with respect to type of bar (strong vs. weak) across barred host galaxies. These results seem to be contrary to the ideas presented in studies such as \cite{2020MNRAS.495.4158F, 2021MNRAS.507.4389G, 2024ApJ...973..129G}, which suggest that bar structures have the capacity to modulate SFR on local scales and thus influence stellar populations. For further discussion, see Section~\ref{sec:4.1}.

When comparing CC subclasses (i.e., types II, Ib, and Ic) to one another, we find that the distribution of specific CC SNe subclasses show little dependence on host galaxy morphology. These results are consistent with the results of studies such as \citet{2011MNRAS.412.1473L, 2012A&A...544A..81H}, which also report minimal differences between the morphological preferences of different CC subtypes. In Appendix~\ref{app:B}, we look at the results associated with type Ic-BL SNe, compared to those of type II, Ib and Ic. We also investigate the host galaxy morphology of other specific type II subclasses (IIn, IIb, and IIP) in Appendix~\ref{app:C}. We find no statistically significant results in both appendices, likely due to low sample sizes across specific types and subclasses. 

In summary, we find that the host galaxies of CC SNe are more likely to exhibit morphologies that are commonly associated with star formation as compared to type Ia SNe, which includes featured disks, smaller bulges, and spiral arms \citep{1998ARA&A..36..189K, 2009ARA&A..47..159B, Querejeta2024, 2014MNRAS.441..599B, 2013ApJ...776...63F}. This is discussed in more detail in Section~\ref{sec:4.1}.

\subsection{Differences in host galaxy morphology across SNe Ia subtypes}
\label{sec:3.2}

\begin{figure}[t]  
\centering
\includegraphics[width=0.47\textwidth]{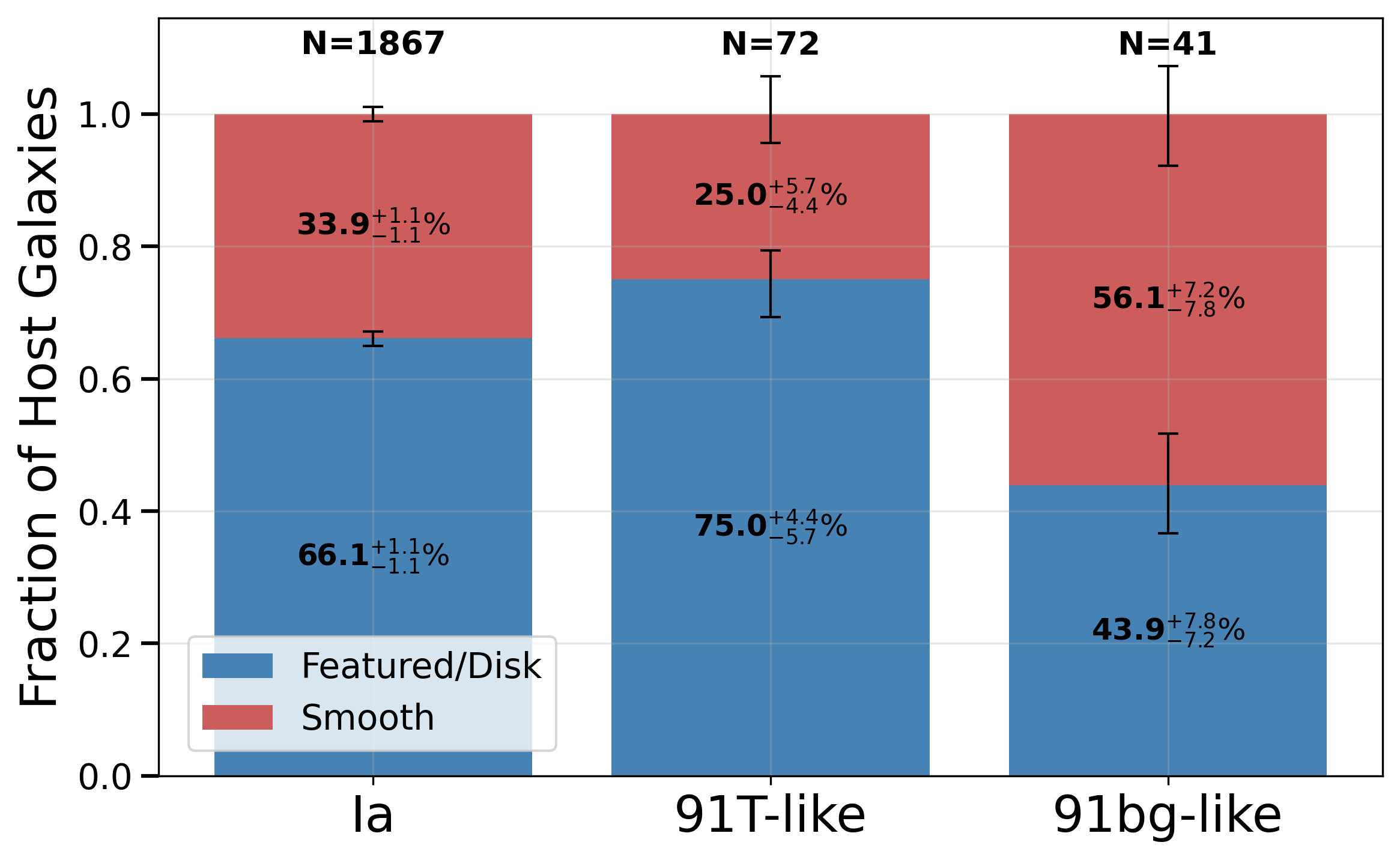}
\caption{Stacked histogram displaying the proportion of featured vs. smooth host galaxies (blue and red, respectively) obtained by aggregating Galaxy Zoo DESI vote fractions \citep{2023MNRAS.526.4768W}. Proportions are shown for the hosts galaxies of different type Ia SNe subtypes (Ia, Ia-91T-like, and Ia-91bg-like, left to right). This plot was generated using all type Ia-host pairs retained in the volume-limited sample. The histogram shows a potentially notable difference between the smooth/featured proportions associated with general type Ia, Ia-91T-like, and Ia-91bg-like, with 91T-like SNe (overluminous) showing a significant ($>3 \sigma$) preference for `featured' galaxies when compared to 91bg-like (underluminous) SNe.}  
\label{fig:9}
\end{figure}

We also consider the different subtypes of type Ia SNe. These include Ia 91T-like, which tend to be overluminous compared to type Ia SNe, and Ia 91bg-like, which tend to be underluminous compared to type Ia SNe \citep{2024ApJ...964..193B}. In Figure~\ref{fig:9}, we show significant differences between the featured/smooth proportions of these subtypes, with $75.0^{+4.4}_{-5.7}\%$ of Ia 91T-like SNe occurring in featured galaxies compared to only $43.9^{+7.8}_{-7.2}\%$ of Ia 91bg-like SNe. These observed differences between the type Ia 91T-like and 91bg-like fractions are statistically significant ($\sigma = 3.28$). These results align closely with those presented in studies such as \citet{2010ApJ...722..566L, 2024MNRAS.533.3517Q}, who report that brighter, more slowly declining Ia 91T-like SNe show a closer association with star-forming, featured hosts than fainter, more rapidly declining Ia 91bg-like SNe. However, further analysis of other morphologies was not conducted due to the low sample size of Ia subtypes and the necessary thresholds that have to be applied to the data to move down the Galaxy Zoo decision tree (see Section~\ref{sec:2.1}), which limited the sample size and associated statistical significance at each node. 

In summary, we find that the host galaxies of type Ia-91T-like SNe tend to be featured, while the host galaxies of type Ia-91bg-like SNe tend to be smooth (i.e. elliptical). See Section~\ref{sec:4.1} for further discussion.

\subsection{Distribution of type Ia and CC SNe across the SFR-M* plane}
\label{sec:3.3}

We matched the galaxies in our volume limited sample to the MPA-JHU catalog to obtain measurements of stellar mass and SFR (see Section~\ref{sec:2.3}). Stellar mass and SFR estimates were only available for 1,537 host galaxies out of our original sample of 3,603.

\begin{figure}[t] 
\centering
\vspace*{0.5em}
\includegraphics[width=0.47\textwidth]{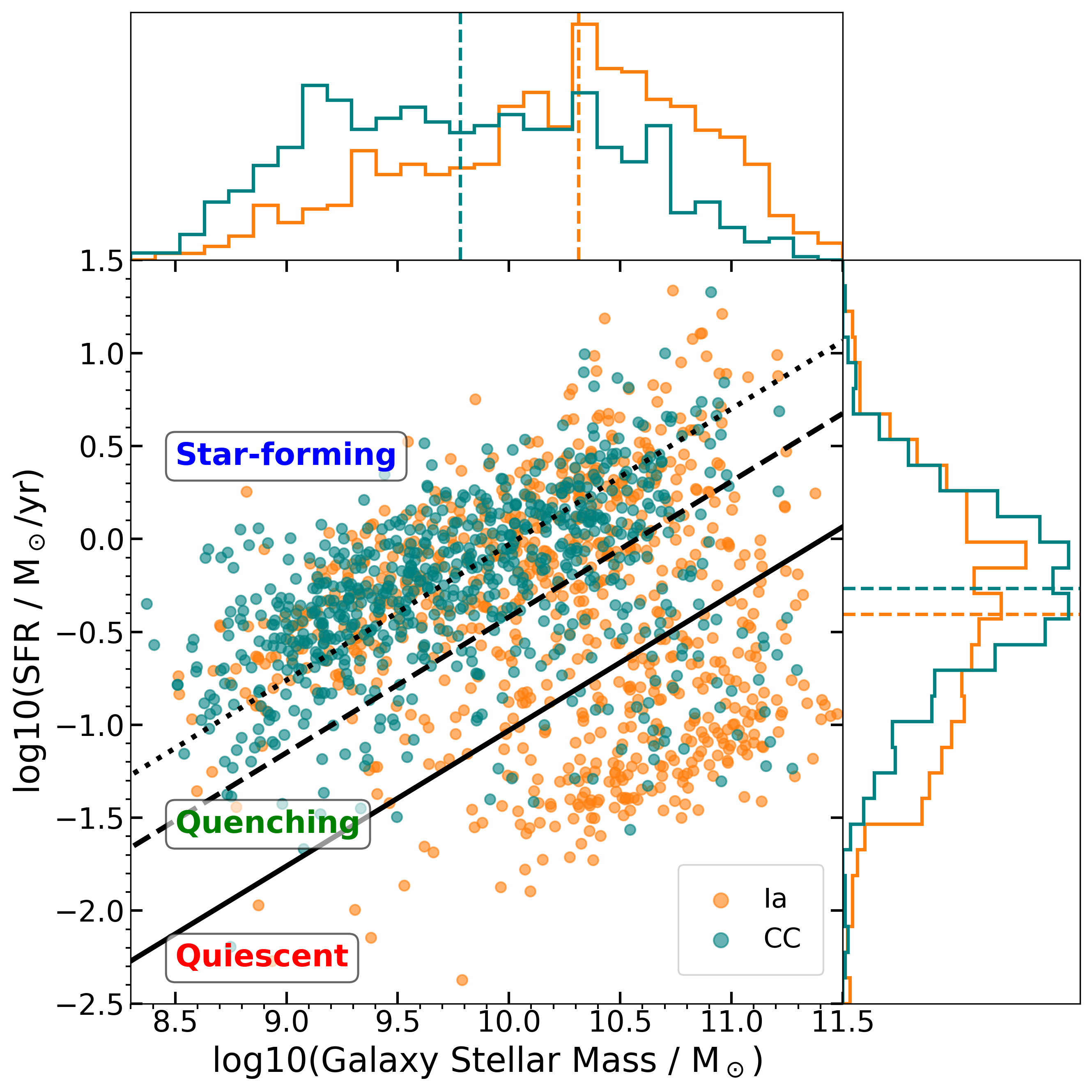}
\caption{Distribution of host galaxy stellar mass and SFR for Type Ia (orange) and CC SNe (teal). The central panel shows the SFR-stellar mass plane, while the histograms above and to the right illustrate the corresponding stellar mass and SFR distributions respectively. The star-forming main sequence (SFMS) from \citet{2018MNRAS.477.3014B} is plotted as a dotted black line, while offsets of $-0.39$ and $-1.0$ dex \citep{2018MNRAS.477.3014B,2014MNRAS.440..889S}, are plotted as dashed and solid black lines respectively. These offsets delineate star-forming, quenching, and quiescent regimes. We find that type Ia hosts tend to be more massive than CC hosts, while CC SNe preferentially occur in galaxies with higher SFRs. The scatter plot highlights the strong association of CC SNe with star-forming hosts, whereas the host galaxies of type Ia SNe are found across the SFR-stellar mass plane.
}
\label{fig:10}
\end{figure}

The stellar mass and SFR distributions of the host galaxies of type Ia and CC SNe are shown in the side panels of Figure~\ref{fig:10}. The data indicate that type Ia SNe tend to occur in more massive galaxies on average when compared to CC SNe (median values of $2.00 \times 10^{10}$ and $5.62 \times 10^{9}\,M_\odot$ respectively). We also find that CC SNe tend to occur in more active, star-forming galaxies on average when compared to type Ia, (median values of $0.54$ and $0.39\,M_\odot\,\mathrm{yr}^{-1}$ respectively). A two-sample Anderson-Darling test indicates that the differences between both stellar mass and SFR median values are both $>3.29\sigma$ significant. These findings align with those of previous investigations, which note that type Ia SNe hosts are generally more massive than CC hosts \citep{2014A&A...572A..38G}. Furthermore, the lower SFRs observed among type Ia hosts is consistent with a greater quantity of quiescent and weakly star-forming galaxies within the type Ia host population, whereas CC SNe are more closely associated with ongoing star formation and star-forming galaxies \citep{1998ARA&A..36..189K, 2005MNRAS.362...41G, 2005AJ....129.1369P, 2006ApJ...648..868S, 2012ApJ...759..107K, 2014A&A...572A..38G}.

The main panel of Figure~\ref{fig:10} shows the distribution of host galaxies of type Ia SNe and CC SNe on the SFR-stellar mass diagram. The plot is overlaid with the star-forming main sequence (SFMS) relationship defined by \cite{2018MNRAS.477.3014B}. This is used to separate the SFR-stellar mass plot into three distinct regions: star-forming (SF; 0.39 dex around the SFMS), quenching (between 1 and 0.39 dex below the SFMS), and quiescent (more than 1 dex below the SFMS; \citealt{2018MNRAS.477.3014B, 2014MNRAS.440..889S}). These designations are analogous to the blue-sequence, green-valley, and red-sequence states mentioned in Section~\ref{sec:1} and commonly defined to separate galaxy evolution into stages in studies like \cite{2018MNRAS.477.3014B, 2020ApJ...904...35P}. We note that CC SNe tend to be concentrated around the SFMS in SF host galaxies, whereas type Ia hosts are found more evenly across the SFR-stellar mass diagram (SF, quenching, and quiescent regimes). 

We compare the proportions of type Ia and CC SNe host galaxies in our sample across galaxy evolutionary states (i.e., SF, quenching, and quiescent regimes) in Table~\ref{tab:2}. We find that $81^{+1.4}_{-1.5}\%$ of CC SNe occur in SF hosts, while only $12^{+1.3}_{-1.1}\%$ and $7^{+1.0}_{-0.8}\%$ occur in quenching and quiescent hosts respectively. By contrast, we find that the hosts of type Ia SNe span a wider range of evolutionary states, including SF, quenching, and quiescent regimes ($53^{+1.7}_{-1.8}\%$, $15^{+1.4}_{-1.2}\%$ and $31^{+1.7}_{-1.6}\%$ respectively). The observed differences between both SF and quiescent proportions across type Ia and CC SNe hosts are statistically significant at levels exceeding $5\sigma$. However, differences between the quenching proportions across type Ia and CC SNe hosts are not significant. These results are consistent with previous studies, which have demonstrated that CC SNe preferentially occur in star-forming spiral and irregular galaxies, whereas Type Ia SNe exhibit a considerably broader distribution of host morphologies \citep{1991AJ....101..845V, 1991ARA&A..29..363V, 2002PASP..114..820V, 2003PASP..115.1280V, 2005PASP..117..773V, 2005AJ....129.1369P, 2012A&A...544A..81H, 2013ApJ...778..167F, 2014MNRAS.444.2428H}. Notably, our exact proportions differ significantly to those produced by \citet{2020ApJ...904...35P}. However, considering that they conduct their investigations using a color-magnitude diagram, these differences may simply be the result of choosing alternative analysis strategies. For further discussion, see Section~\ref{sec:4.3}.

\begin{table}[t]
\centering
\small
\setlength{\tabcolsep}{4pt}

\begin{tabular}{lccc}
\hline
SNe Type & SF Hosts & Quenching Hosts & Quiescent Hosts \\
\hline
Ia (792) & $53^{+1.7}_{-1.8}\%$ & $15^{+1.4}_{-1.2}\%$ & $31^{+1.7}_{-1.6}\%$ \\
CC (745) & $81^{+1.4}_{-1.5}\%$ & $12^{+1.3}_{-1.1}\%$ &  $7^{+1.0}_{-0.8}\%$ \\
\hline
\end{tabular}

\caption{The distribution of Type Ia (792) and core-collapse SNe (745) across host galaxy evolutionary stages (SF, quenching, and quiescent in SFR-stellar mass space). We determine that a large proportion of CC SNe ($81^{+1.4}_{-1.5}\%$) are concentrated in the SF host regime, while only $7^{+1.0}_{-0.8}\%$ of CC host galaxies fall into the quiescent regime. By contrast, type Ia SNe hosts are more evenly spread across evolutionary regimes.}
\label{tab:2}

\end{table}

\begin{figure*}[t]
\centering
\includegraphics[width=1.0\textwidth]{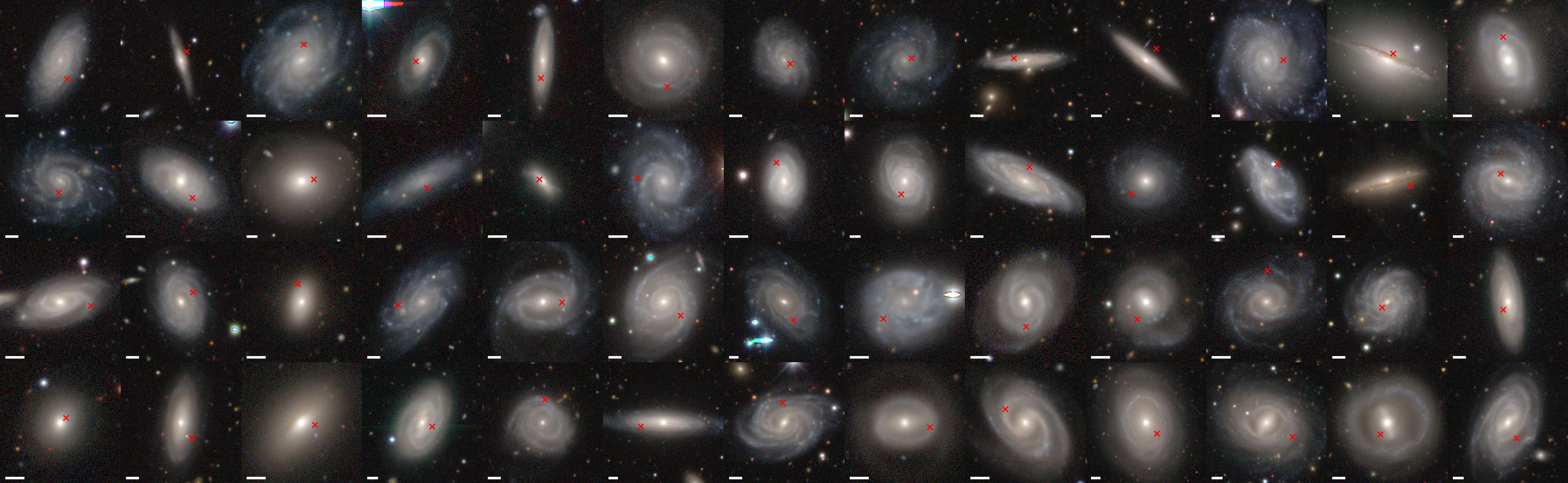}
\caption{Images of all quiescent CC-hosts ($n=52$), defined as the host galaxies of CC SNe that fall into the quiescent regime ($< -1.0$ dex) in the SFR-stellar mass plane. These images have been pulled from the DESI Legacy Imaging Surveys \citep{2019AJ....157..168D} and marked with the position of their matched SNe (red crosses on each image). We also provide a white line representing 10 arcseconds in the bottom left corner of each image to account for the diversity in galaxy size and subsequent image scale across our sample. We order these images according to their distance to the SFMS, with the closest (most SF) at the top left, and the furthest (most quiescent) at the bottom right. We see a large quantity of quiescent disk-like hosts, which may indicate a number of `red spiral' galaxies.}
\label{fig:11}
\end{figure*}

While only $7\%$ of core-collapse SNe in our sample (or 52 out of 745 CC SNe) occur in quiescent host galaxies, as defined by the method shown in Figure~\ref{fig:10}, this is still a larger fraction than has been found in previous studies \citep{2020ApJ...904...35P}. The host galaxies of these 52 CC SNe are visualized in Figure~\ref{fig:11}, overlaid with the relative position of their matched SNe, and ordered with respect to host distance from the SFMS. Notably, a substantial fraction of these galaxies do not exhibit the smooth morphologies typically associated with quiescent systems, which are predominantly bulge-dominated, early-type (elliptical and S0) galaxies \citep{2001AJ....122.1861S, 2009ARA&A..47..159B, 2024ApJ...964..192I}. Instead, they appear `featured' and/or disk-like. 

\begin{figure*}[t]
\centering
\includegraphics[width=1.0\textwidth]{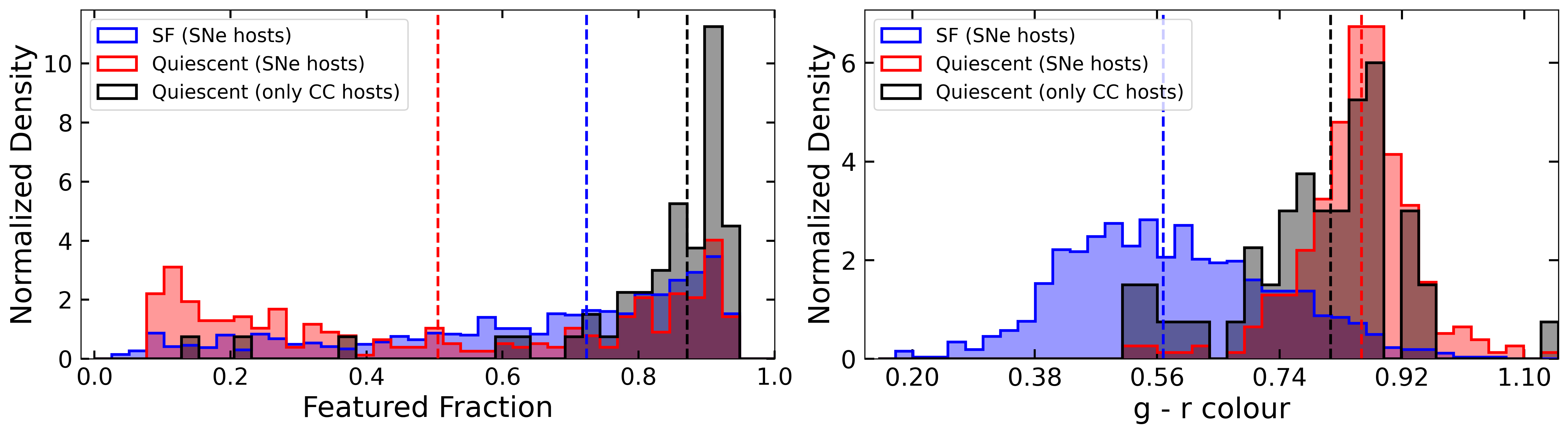}
\caption{Normalized distributions of the Galaxy Zoo featured fraction (left panel) and g-r color (right panel) for quiescent hosts of CC SNe ($n=52$, gray), SF galaxies ($n=1,024$, blue), and quiescent hosts of both CC and non-CC SNe ($n=301$, red). Plots indicate that quiescent CC hosts exhibit higher featured fractions than SF hosts, with median values of 0.872 and 0.724 (black and blue dotted lines respectively). In contrast, quiescent CC hosts are nearly as red as the overall population of quiescent hosts, with $g-r$ median values of 0.815 and 0.860 (black and red dotted lines respectively). These results seem to indicate a notable population of `red spiral' galaxies \citep{2010MNRAS.405..783M}.
}
\label{fig:12}
\end{figure*}

This is studied in greater detail in Figure~\ref{fig:12}, where we show the distribution of the Galaxy Zoo featured vote fraction (left panel) and $g-r$ color (right panel) of the quiescent host galaxies of CC SNe alongside both the general population of SF and quiescent host galaxies. Indeed, we observe that the quiescent host galaxies of CC SNe tend to be more featured than the the SF population (featured fraction median values of 0.872 and 0.724 respectively) while nearly as red as the general quiescent population (median $g-r$ color values of 0.815 and 0.860 respectively). Two-sample Anderson-Darling tests indicate that these differences are $>3.29\sigma$) significant. Together, this suggests that a large fraction of the 52 quiescent host galaxies of CC SNe are so-called red spiral galaxies \citep{2010MNRAS.405..783M}. This is discussed in greater detail in Section~\ref{sec:4.4}.

Finally, we note that, of the 52 quiescent host galaxies of CC SNe, 3 are actually elliptical (smooth) galaxies. This suggests that $0.4^{+0.4}_{-0.1}\%$ of CC SNe appear in `smooth’ elliptical quiescent host galaxies, which is in agreement with the proportion produced by \cite{2022ApJ...927...10I} ($0.3^{+0.3}_{-0.1}\%$).

In summary, we find that CC SNe are strongly associated with actively star-forming host galaxies while type Ia SNe are more broadly distributed across the SFR-stellar mass plane and preferentially occur in more massive hosts. We also find a non-negligible proportion (~7$\%$) of CC SNe that occur in host galaxies that are quiescent, optically red, and highly `featured' (disk-like), suggesting the presence of a population of `red spiral' galaxies. Finally, we note that only ~0.4$\%$ of CC SNe occur in `smooth' (elliptical galaxies), a number consistent with previous estimates \citep{2022ApJ...927...10I}. For further discussion, see Section~\ref{sec:4.4}.

\section{Discussion}
\label{sec:4}

\subsection{Host Morphology and SNe Distributions}
\label{sec:4.1}
Our results demonstrate a clear and statistically significant difference between the morphology of the host galaxies of CC SNe (i.e., II, Ib, and Ic) and those of type Ia SNe. As visualized in Figure~\ref{fig:5}, CC SNe appear more prone to occur in featured disk-like systems compared to type Ia SNe. This is expected, as CC SNe are known to be associated with recent star formation \citep{2012MNRAS.424.1372A}, and featured disk galaxies tend to be more star-forming than their smooth elliptical counterparts \citep{1998ARA&A..36..189K, 2009ARA&A..47..159B}. These trends are also consistent with previous investigations of SNe host-galaxy morphology. For example, \cite{1991AJ....101..845V, 1991ARA&A..29..363V, 2012A&A...544A..81H, 2013ApJ...778..167F} demonstrate that host morphology is a strong discriminator between type Ia and CC SNe, with CC SNe occurring predominantly in late-type, star-forming systems. Similarly, \citet{2014MNRAS.444.2428H} find that the relative frequency of type Ia SNe decreases relative to CC SNe when considering later spiral morphological types, further supporting the idea that CC SNe occur preferentially in disk-dominated, actively star-forming galaxies.

The association between CC SNe and host galaxies with smaller central bulges made visible in Figure~\ref{fig:6} aligns well with the results of studies such as \citet{2008ApJ...687.1201K, 2012A&A...544A..81H, 2014MNRAS.444.2428H}, which demonstrate that CC SNe preferentially occur in late-type disk-dominated spiral galaxies rather than early-type bulge-dominated systems. This distinction may be explained by studies like \cite{2014MNRAS.441..599B, 2013ApJ...776...63F}, which suggest that central bulges tend to amplify local `inside-out' quenching processes that lower SFR in the central regions of galaxies. Conversely, the association between type Ia SNe and hosts with larger central bulges is consistent with the results of \citet{zhang2021}, who found that type Ia SNe hosts tend to be more bulge-dominated than control galaxies with comparable stellar mass and SFR distributions.

Likewise, and as observed in Figure~\ref{fig:7}, the occurrence of a greater fraction of CC SNe in hosts with spiral arms compared to type Ia SNe is consistent with results presented in studies like \citet{1991AJ....101..845V, 1991ARA&A..29..363V, 2014MNRAS.444.2428H}, where it is noted that CC SNe preferentially occur in late-type spiral systems when compared to type Ia SNe. This association between CC SNe and spiral morphologies is anticipated given that SFR may be nominally enhanced within and around the arms themselves \citep{Querejeta2024}. However, considering that we only observe very slight differences between the prevalence of type Ia and CC SNe in spiral hosts, our results do not necessarily disagree with the hypothesis that spiral arms only gather material without enhancing global SFR \citep{2021A&A...656A.133Q, 2024ApJ...973..137S}. More localized studies comparing the distribution of CC SNe within and between spiral arms across individual galaxies may help clarify whether spiral arms actively trigger star formation or primarily concentrate material that would have formed stars regardless.   

By contrast, type Ia SNe are distributed more evenly across galaxy types and morphologies, including large contributions from `smooth' (elliptical) galaxies, consistent with the results of studies such as \citet{2002PASP..114..820V, 2003PASP..115.1280V, 2005PASP..117..773V}. This may be explained by the expectation that type Ia progenitors arise from older, more diverse stellar populations with delayed evolution timescales, and thus depend less on recent SF and star-forming structures \citep{2014ARA&A..52..107M, RuiterSeitenzahl2025}. Consequently, morphological structures tied to ongoing star-formation (e.g., spiral arms, bars, and disk-like morphologies) should introduce weaker constraints on the distribution of type Ia SNe than on the distribution of CC SNe.

However, we also note that a number of morphological classifications, including bar strength, do not significantly alter the relative proportion of CC SNe to type Ia SNe (see Figure~\ref{fig:8}). Although this may suggest that SNe distributions depend primarily on the overall SFR of their host galaxies, it may also indicate a more local dependence than we are able to capture here. The latter hypothesis seems more likely in light of studies like \cite{2020MNRAS.495.4158F, 2021MNRAS.507.4389G, 2024ApJ...973..129G}, which suggest that features like bars have the capacity to modulate SFR on local scales. Thus, real correlations between these morphological structures and the localized distributions of different SNe types might be missed when we consider their effects across entire galaxies. Additional analysis will be required to assess this hypothesis. This could be achieved by creating segmentation models of barred galaxies. For example, \cite{2024ApJ...973..129G} have shown that strongly barred galaxies tend to have higher SFR in both their central regions and at the ends of the bar. Such segmentation masks can be used to investigate whether we see higher proportions of CC SNe within these specific regions of their host galaxies.

Within the CC subclass itself (i.e., between types II, Ib, and Ic), we find only marginal differences in host morphology, with all trends remaining below statistical significance. The lack of significant differences in host morphology between different CC SNe subclasses aligns well with the conclusions of previous investigations. Both \citet{2011MNRAS.412.1473L} and \citet{2012A&A...544A..81H} also report similar morphological preferences among the hosts of different CC SNe subclasses. The absence of strong morphological differences (i.e., featured/smooth hosts, spiral arms, bars etc.) seems to suggest that specific CC progenitor channels depend little on host morphology. Indeed, past work has indicated that SNe rates within the CC subclass are largely dependent on global metallicity and mass-loss processes associated with binary interactions, stellar winds, and progenitor composition \citep{2025MNRAS.540.3094G, 2012ARA&A..50..107L}. 

Among the type Ia SNe subtypes considered in this work, we note that type Ia 91T-like SNe show a clear preference for `featured' galaxies compared to 91bg-like SNe and type Ia SNe in general (see Figure~\ref{fig:9}). This is consistent with the results of studies like \cite{2010ApJ...722..566L, 2024MNRAS.533.3517Q}, and expected given that type Ia 91T-like SNe arise from more massive, short lived progenitors than type Ia 91bg-like SNe, and thus trace recent SF and star-forming host galaxies more closely than dimmer, smaller, longer-lived Ia 91bg-like SNe. However, further investigation of additional morphologies was not pursued due to the limited sample sizes of type Ia subtypes and the voting thresholds required to progress through the Galaxy Zoo decision tree (see Section~\ref{sec:2.1}). These criteria further reduced the number of galaxies available at each node, thereby limiting the statistical significance of all subsequent results.

Taken together, this work shows that there are clear correlations between host galaxy morphology and SNe type distributions. These connections can be used to increase the performance of SNe classifiers that utilize host galaxy information, such as \citet{2025ApJS..276....3V} and \citet{2026ApJS..283...55B}.

\subsection{Spatial distribution of SNe}
\label{sec:4.2}
In Section~\ref{sec:2.4}, we found that CC SNe tend to occur farther from their host centers compared to type Ia SNe (see Figure~\ref{fig:4}). These observed differences are consistent with those reported in studies such as \citet{2016MNRAS.456.2848H}, where it was noted that CC SNe tend to have slightly larger normalized radii than type Ia SNe. However, they are inconsistent with the findings of both \citet{2008Ap.....51...69H} and \citet{2017ewas.confE.449K}, which indicate respectively that CC SNe tend to be more centrally concentrated in spiral hosts, and that there are no statistically significant differences between the normalized radial distributions of type Ia and CC SNe across spiral host galaxies. The fact that we observe that CC SNe occur farther from host center on average compared to type Ia SNe might be partially explained by the aforementioned association between CC SNe and `featured' disk-like galaxies, which traditionally host SF across the entire disk \citep{2016MNRAS.456.2848H}. These differences are also likely to be amplified by significant contributions of type Ia progenitors from older central-bulge populations \citep{2014MNRAS.441..599B} and inversely, a minimal presence of CC SNe in the central regions of massive galaxies due to `inside-out' quenching processes \citep{2015Sci...348..314T}. Morphological features such as spiral arms and bars may also play a role, as they have been shown to redistribute gas and trigger enhanced SF, respectively, in both the central and outer regions of galaxies \citep{Querejeta2024, 2021MNRAS.507.4389G, 2024ApJ...973..129G}. As such, it seems plausible that galaxies exhibiting these features would host more CC SNe farther from their center compared to type Ia SNe. Finally, it is also important to note that the central regions of galaxies are often incredibly bright and may introduce observational biases in our sample, particularly where the detection of dimmer CC SNe is concerned \citep{2009A&A...508.1259H}. As a result, observed differences in the radial distributions of our sample of type Ia and CC SNe might appear more extreme than they actually are.  

\subsection{Host stellar mass, SFR, and Evolutionary States}
\label{sec:4.3}
Using the MPA-JHU stellar mass and SFR estimates described in Section~\ref{sec:2.3}, we find that CC SNe tend to occur in hosts with higher SFRs compared to type Ia SNe (see the right panel of Figure~\ref{fig:10}). This is consistent with the strong dependence of massive, short-lived CC progenitors on recent SF, and inversely, the inclusion of quiescent and weakly star-forming galaxies within the type Ia host population \citep{1998ARA&A..36..189K, 2005MNRAS.362...41G, 2006ApJ...648..868S, 2012ApJ...759..107K, 2014A&A...572A..38G}. By comparison, the delayed progenitor channels of type Ia SNe show a much weaker dependence on recent SF, and tend to depend much more on host stellar mass than do CC SNe \citep{2005MNRAS.362...41G}. As such, the results presented in the top panel of Figure~\ref{fig:10}, which indicates that type Ia SNe host galaxies tend to be more massive than CC hosts, are expected and consistent with with the interpretation that more massive galaxies tend to host older stellar populations (and thus Ia progenitors) \citep{2005MNRAS.362...41G, 2014A&A...572A..38G, 2014MNRAS.438.1391P}. Together, observed differences in host stellar mass and SFR provide a physical basis for the morphological trends discussed in previous sections, where galaxies with actively star-forming structures preferentially host CC SNe and those without such structures tend to host a comparatively higher quantity of type Ia SNe. 

These trends are well represented in the SFR–stellar mass diagram visualized in the main panel in Figure~\ref{fig:10}, where the host galaxies of CC SNe are strongly concentrated around the star-forming main sequence, while type Ia hosts span star-forming, quenching, and quiescent regimes. Specifically, in Table~\ref{tab:2} we observe that $81\%$ of CC SNe occur in SF hosts, while only $12\%$ and $7\%$ are found in quenching and quiescent hosts respectively. By contrast, $53\%$ of type Ia hosts are SF, $15\%$ are quenching, and $31\%$ are quiescent. These proportions seem to be consistent with the results presented in previous studies, which have demonstrated that CC SNe preferentially occur in star-forming late-type spiral and irregular galaxies, whereas type Ia SNe exhibit a considerably broader distribution of host morphologies, which included both late-type spirals and quiescent elliptical galaxies \citep{1991AJ....101..845V, 1991ARA&A..29..363V, 2002PASP..114..820V, 2003PASP..115.1280V, 2005PASP..117..773V, 2005AJ....129.1369P, 2012A&A...544A..81H, 2013ApJ...778..167F, 2014MNRAS.444.2428H}.

We compare these proportions to those produced by \cite{2020ApJ...904...35P}, who utilize a sample derived from the SDSS survey and define blue cloud, green valley, and red-sequence designations across color-magnitude space (analogous to SF, quenching, and quiescent regimes respectively). Notably, the proportions of the host galaxies of Type Ia SNe are similar across these regimes ($53^{+2.0}_{-2.0}\%$, $15^{+1.0}_{-1.0}\%$ and $31^{+2.0}_{-2.0}\%$ compared to $47^{+2.0}_{-2.0}\%$, $19^{+2.0}_{-2.0}\%$ and $31^{+2.0}_{-2.0}\%$ respectively). However, the proportions of the host galaxies of CC SNe diverge slightly, where we find a higher fraction of CC hosts in SF host galaxies ($81^{+2.0}_{-2.0}\%$ vs. $64^{+3.0}_{-3.0}\%$) and inversely, a lower fraction in quenching and quiescent hosts ($12^{+1.0}_{-1.0}\%$ and $7^{+1.0}_{-1.0}\%$ compared to $19^{+3.0}_{-3.0}\%$ and $11^{+2.0}_{-2.0}\%$ respectively). However, these inconsistencies may simply reflect the fact that we are not comparing across directly compatible regimes, as we use the SFR-stellar mass plane to divide our sample into different evolutionary states, while \cite{2020ApJ...904...35P} use a color-magnitude diagram. Because optical color is an indirect proxy for host SFR, estimates may be influenced by additional properties such as dust attenuation, metallicity, and stellar population age \citep{2007ApJS..173..293W, 2013ApJ...772....8J}. Although direct SFR estimates (e.g. H$\alpha$; see Section~\ref{sec:2.3}) are subject to a similar set of confounding variables, they also tend to be a more accurate measure of SFR than optical color alone \citep{2006ApJ...642..775M}, and thus provide a better framework with which to trace CC SNe distributions. 

Notably, the finding that a consequential $7\%$ of CC SNe occur in quiescent galaxies across the SFR-stellar mass diagram seems to suggest that CC SNe can still occur in galaxies that are not actively star-forming. However, if we add the Galaxy Zoo vote fractions to find smooth galaxies among this sample of quiescent host galaxies, we note that only 3 of the 745 CC SNe analyzed ($0.4^{+0.4}_{-0.1}\%$) occur in galaxies that are both quiescent and elliptical. This proportion is only slightly higher than the proportion reported in \cite{2022ApJ...927...10I} ($0.3^{+0.3}_{-0.1}\%$), which was derived using a similar framework and host populations from the Bright Transient Survey (BTS). Because `smooth' elliptical galaxies tend to be older, gas depleted, and much more quiescent than `featured' galaxies, we expect to find significantly less CC SNe in such hosts \citep{2001AJ....122.1861S, 1998ARA&A..36..189K, 2005MNRAS.362...41G, 2009ARA&A..47..159B}. However, considering that we still see a small quantity of CC SNe in these elliptical galaxies, it is likely that they occasionally retain some residual SF into the quiescent regime, possibly due to merging events or gravitational interactions \citep{2008A&A...488..523H}.

\subsection{Evidence for red spiral hosts}
\label{sec:4.4}
Subsequently, our non-negligible ($7\%$, $n=52$) population of CC SNe found in quiescent galaxies appears to consist of mostly `featured' galaxies (see Figure~\ref{fig:11}). This is somewhat unexpected, as populations of quiescent galaxies tend to be dominated by smooth early-type morphologies \citep{1998ARA&A..36..189K, 2001AJ....122.1861S, 2009ARA&A..47..159B}. Indeed, we note that this subset exhibits unexpectedly high featured fractions compared to both the general quiescent population and the SF population, as visualized in the left panel of Figure~\ref{fig:12}. Likewise, and as visualized in the right panel of Figure~\ref{fig:12}, they are almost as red in $g-r$ color as the general quiescent population. While optical color and morphology are strongly correlated, they are not interchangeable, and neither property alone provides a reliable means of identifying disk-dominated quiescent systems \citep{2022MNRAS.510.4126S}. However, when considered together, this combination of disk-like morphology and red optical color is consistent with a population of `red spiral' galaxies, a rare class of galaxy described by \cite{2010MNRAS.405..783M}. 

These `red spiral' galaxies are typically characterized as being more massive and more quiescent than their `blue spiral' counterparts, even though they retain morphological structures typically associated with actively star-forming systems \citep{2010MNRAS.405..783M}. However, `red spirals' generally exhibit higher levels of star formation than similarly colored elliptical galaxies, suggesting that optical color alone may not reliably trace the star-formation activity of these systems \citep{2012A&A...543A.132C, 2013MNRAS.432..359T}. Previous work has also indicated that `red spirals' might trace distinct evolutionary paths that involve prolonged periods of isolated quenching \citep{2014MNRAS.440..889S, 2021ApJ...916...38Z}. This process could be dependent on central bulge growth, which has been postulated to suppress star formation, stabilize disks against fragmentation, and preserve `featured' morphologies \citep{2009ApJ...707..250M}.

Thus, a large fraction of CC SNe in quiescent systems may arise in galaxies that are structurally `featured' (disk-dominated), but with uncharacteristically low SFR, likely due to some significant suppression mechanism (e.g., central bulge growth). This supports a scenario in which residual SF may persist in the period following quenching, either due to very recent or incomplete suppression. If we assume the `inside-out' hypothesis associated with central bulge growth and subsequent quenching, it may be that SF persists in the outer regions of galaxies while it is simultaneously suppressed in the center \citep{2015Sci...348..314T, 2020A&A...635A.177B, 2026ApJ..1001...75G}. Because the MPA-JHU SFR estimates are extrapolations of local measurements taken from the central regions of galaxies (see Section~\ref{sec:2.3}), estimates for systems with strong radial variations in star-formation activity (i.e. centrally quenched galaxies) may fail to account for ongoing SFR in the outer regions of galaxies.

This possibility appears to be supported observationally in Figure~\ref{fig:11}, where we find a number of spiral galaxies with red centers and comparatively bluer outer regions. Similar behavior has also been reported by \citet{2026ApJ..1001...75G}, where it was found that some optically red spiral galaxies host bulge-quenched inner disks while retaining star-formation in the outer disks. This suggests that global optical colors and SFR estimates can mask the presence of ongoing SF and provides a plausible environment in which CC SNe may still occur despite a galaxy's perceived quiescence. 

Alternatively, it could also be the case that these hosts are not significantly suppressed (quiescent), but appear suppressed due to large quantities of dust that obscures existing SF \citep{2018ApJ...859...56T}. As discussed in \cite{2007ApJS..173..293W}, \cite{2009MNRAS.393.1302W}, and \cite{2010MNRAS.405..783M}, some transitional hosts (quenching and/or green valley) can become dust-reddened, whereby large quantities of dust obscure the presence of active SF and make galaxies appear quiescent. While this might explain why our population of quiescent galaxies hosting CC SNe are more star-forming than estimates suggest, recent work conducted by \citet{2022A&A...667A..27L} seems to indicate that the majority of `red spirals' are actually quenched and not simply dust-reddened systems. This builds upon earlier findings in \cite{2010MNRAS.405..783M}, where it was noted that dust is not more common within red-spiral systems as compared to their blue spiral counterparts. Altogether, this supports the `inside-out' quenching hypothesis rather than the dust-reddened hypothesis. Ultimately, more observational work will likely be required to understand why these CC SNe persist in seemingly quiescent `featured' galaxies. 

\section{Conclusion}
\label{sec:5}
We present a statistical analysis of the morphology of SNe host galaxies using a volume-limited sample of 3,603 SNe matched to their host galaxies and Galaxy Zoo DESI classifications. We find a clear distinction between the host galaxy morphology of CC and Type Ia SNe, with CC SNe displaying a notable preference for `featured’ (disk-dominated) galaxies, higher SFR environments, and morphological structures like spiral arms. By comparison, type Ia SNe are distributed across a wider range of stellar masses and star formation regimes and occur more often in galaxies with larger central bulges. These results reinforce both the dependence of CC progenitors on recent star formation and the delayed, older progenitor channels of Type Ia SNe. 

We also identify that $7^{+1.0}_{-0.8}\%$ of all CC SNe appear in quiescent galaxies, the majority of which are highly featured and optically red, consistent with being `red spirals’. By contrast, only $0.4^{+0.4}_{-0.1}\%$ of all CC SNe appear in quiescent elliptical galaxies. This suggests that CC SNe can occur in systems that are structurally disk-like but globally quenched, which may reflect  residual or recently suppressed star formation. Overall, our results suggest that galaxy morphology encodes environmental information beyond what is captured by global stellar mass and SFR estimates alone. The presence of CC SNe in red spirals further highlights the complex relationship between morphology, star formation, and stellar endpoints. 

This work represents a first step towards studying the correlations between SNe distributions and host galaxy morphology on a large scale. As more transient and galaxy data becomes available, the combination of detailed morphological classifications and accurate host galaxy global property estimates will enable more detailed studies of SNe distributions and their connection to host galaxy evolution. Future work will involve a more spatially resolved analysis by incorporating segmentation models. 

\begin{acknowledgments}

TG is a Canadian Rubin Fellow at the Dunlap Institute. The Dunlap Institute is funded through an endowment established by the David Dunlap family and the University of Toronto. TG is also supported through the LSST-DA Catalyst Fellowship; this publication was thus made possible through the support of grant 62192 from the John Templeton Foundation to LSST-DA.

JKL and MRD acknowledge support from the University of Toronto and Hebrew University of Jerusalem through the University of Toronto - Hebrew University of Jerusalem Research and Training Alliance program.

M.R.D. acknowledges support from NSERC through grant RGPIN-2025-06224, the Canada Research Chairs Program (CRC-2023-00127), the Ontario ERA program (ER22-17-164) and the Dunlap Institute at the University of Toronto.

The data in this paper are the result of the efforts of the Galaxy Zoo volunteers, without whom none of this work would be possible. Their efforts are individually acknowledged at \url{http://authors.galaxyzoo.org}.

\end{acknowledgments}

\software{\texttt{Astropy} \citep{astropy_2013, astropy_2018, astropy_2022}, \texttt{Matplotlib} \citep{matplotlib_2007}, \texttt{NumPy} \citep{numpy_2020}, \texttt{SciPy} \citep{scipy_2020}, \texttt{Pandas} \citep{article} \texttt{coordinate\_matching}\footnote{\url{https://github.com/tobiasgeron/coordinate_matching}}}

\clearpage
\appendix

\section{SNe Distributions and Spiral Morphologies}
\label{app:A}

\begin{figure*}[t]
\centering
\includegraphics[width=0.6\textwidth]{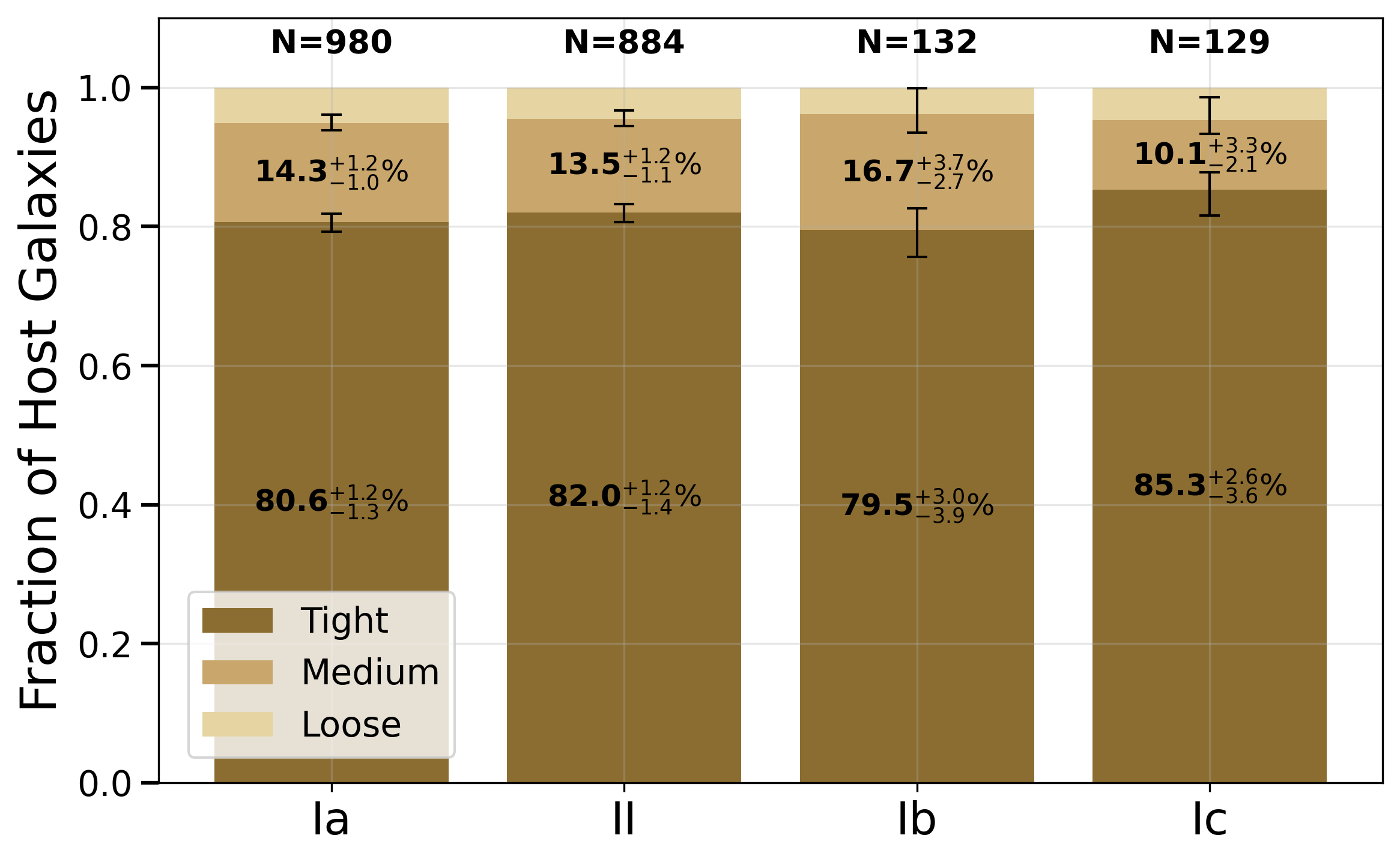}
\caption{Stacked histogram displaying the proportion of spiral galaxies with arms that are wound tight, medium, or loose (dark brown, light brown, and beige stacks respectively) obtained by aggregating Galaxy Zoo DESI vote fractions \citep{2023MNRAS.526.4768W}. Proportions are shown for the hosts galaxies of different SNe types (Ia, II, Ib, Ic, left to right). This plot was generated using the subset of 2,125 SNe-galaxy pairs defined as the `featured, not-edge on, spiral' members of the original volume-limited sample (see Section~\ref{sec:2.1}). In order to reduce visual clutter, we have decided not to show proportions, upper and lower error values, and associated error bars for stacks that represent less than $6.5\%$ of the total votes in an SNe type. We note no statistically significant difference between the proportions of tight, medium, and loosely wound spiral hosts across the different types of SNe considered. Together, this suggests that spiral winding characteristics do not play a significant role in regulating the distribution of SNe types between galaxies.
}

\label{fig:13}
\end{figure*}

We utilize the same methodology described in Section~\ref{sec:2.1} to analyze differences in host spiral arm winding characteristics (i.e., tight, medium, and loose spirals) between the different types of SNe they host. In Figure~\ref{fig:13}, we note that the proportions of tight, medium, and loose spiral hosts do not differ significantly ($< 3 \sigma$) between type Ia and CC SNe, nor do they differ significantly between the general CC subtypes (i.e., type II, Ib, and Ic). Consequently, it appears that spiral winding characteristics do not play a significant role in regulating progenitor populations and subsequent SNe distributions between host galaxies. 

\begin{figure*}[t]
\centering
\includegraphics[width=0.6\textwidth]{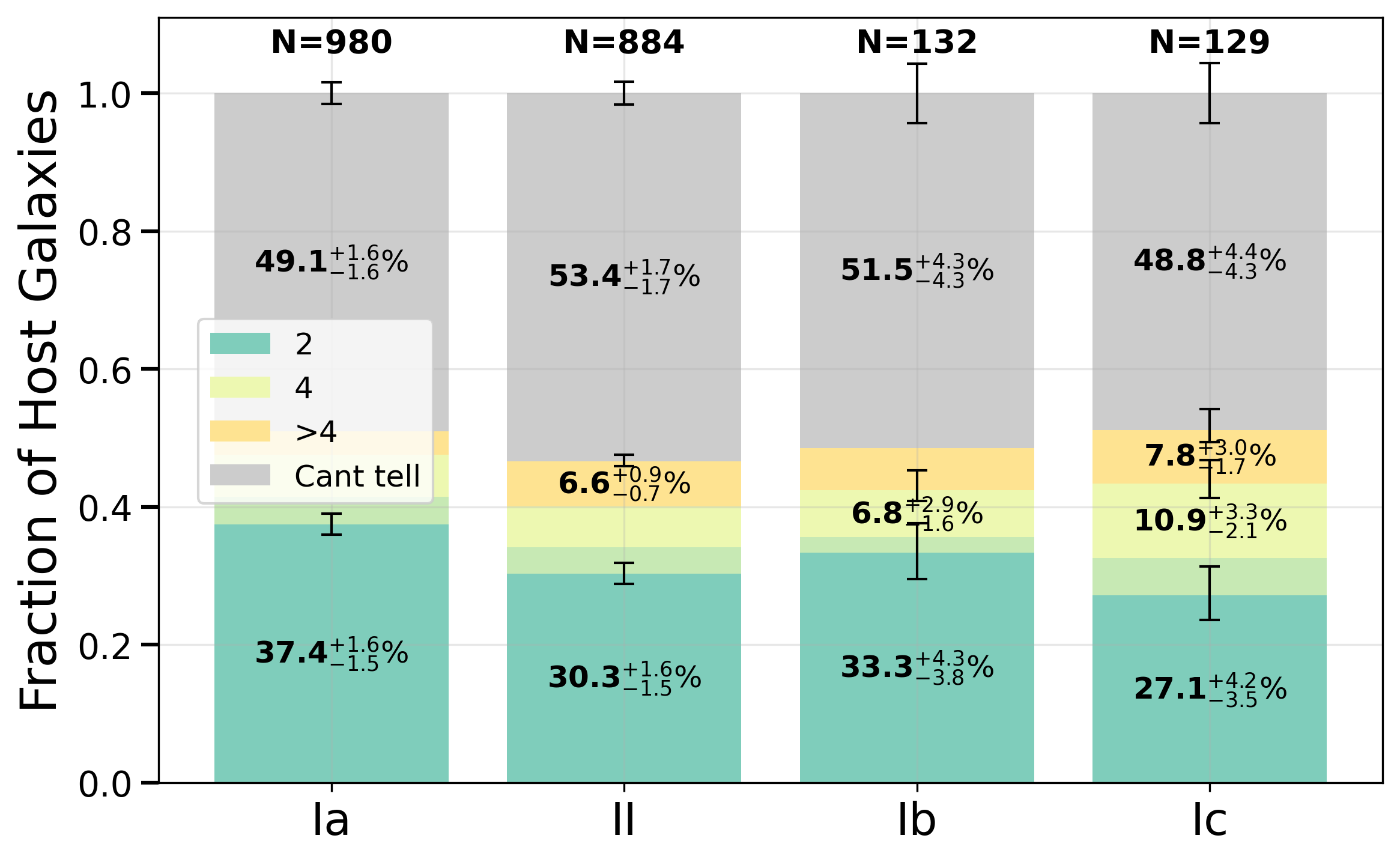}
\caption{Stacked histogram displaying the proportion of spiral galaxies with 2, 3, 4, greater than 4, or an unknown quantity of spiral arms (turquoise, green, yellow, orange, and gray stacks respectively) obtained by aggregating Galaxy Zoo DESI vote fractions \citep{2023MNRAS.526.4768W}. Proportions are shown for the hosts galaxies of different SNe types (Ia, II, Ib, Ic, left to right). This plot was generated using the subset of 2,125 SNe-galaxy pairs defined as the `featured, not-edge on, spiral' members of the original volume-limited sample (see Section~\ref{sec:2.1}). In order to reduce visual clutter, we have decided not to show proportions, upper and lower error values, and associated error bars for stacks that represent less than $6.5\%$ of the total votes in an SNe type. We note no statistically significant differences between spiral arm counts across the different types of SNe considered, except when comparing the 2-arm fractions of type Ia and type II host galaxies. Together, this seems to suggest that host galaxy spiral arm count plays only a minor role role in regulating SNe distributions between galaxies. 
}
\label{fig:14}
\end{figure*}

We also analyze host galaxy spiral arm counts across the different types of SNe they host. As shown in Figure~\ref{fig:14}, we find almost no statistically significant differences between the fractions of host galaxies that exhibit a given spiral arm count (e.g., two-armed systems) across the different types of SNe they host. However, we do note a significant difference ($\sigma = 3.23$) between the fractions of two-armed host galaxies of type Ia and type II SNe ($37.4^{+1.6}_{-1.5}\%$ and $30.3^{+1.6}_{-1.5}\%$ respectively). By contrast, the differences between the fractions of type Ia SNe and type Ib and Ic are not significant ($\sigma = 0.89$ and $\sigma = 2.29$ respectively). Thus, while two-armed spiral structures seem to promote the occurrence of more type Ia SNe, other spiral configurations (e.g., 3, 4 or $>$ 4 armed spiral structures) do not appear to affect SNe distributions significantly. 

Because studies like \cite{2016MNRAS.459.3130A} have shown that spiral arms tend to effect the physical distribution of CC progenitor populations within their host galaxies differently to type Ia SNe, it follows that different spiral morphologies should have a demonstrable effect on SNe distribution between galaxies. Likewise, studies such as \cite{2018MNRAS.478..932H, 2022MNRAS.515.3875P, 2023A&A...680L..14R}, suggest that spiral structures may evolve in tandem with their host galaxies, potentially linking specific spiral morphologies to distinct states of galaxy evolution and the progenitor populations that tend to be favored within those states. In particular, \citet{2022MNRAS.515.3875P} noted an inverse relationship between the number of spiral arms a galaxy has and its specific star-formation rate (sSFR), which suggests that galaxies with more spiral arms might host less CC SNe by comparison. Thus, while we do not find much substantiating evidence in Figures~\ref{fig:13} and ~\ref{fig:14}, it seems more likely than not that spiral winding characteristics and arm count play some sort of role in regulating SNe distributions within their host galaxies (e.g., at different radial distances). Further study comparing the SNe distributions across spiral morphologies with respect to radial distance and/or between arm and inter-arm regions would be necessary to assess these speculations.

\section{Morphology of type Ic-BL SNe host galaxies}
\label{app:B}

\begin{figure*}[t]
\centering
\includegraphics[width=0.6\textwidth]{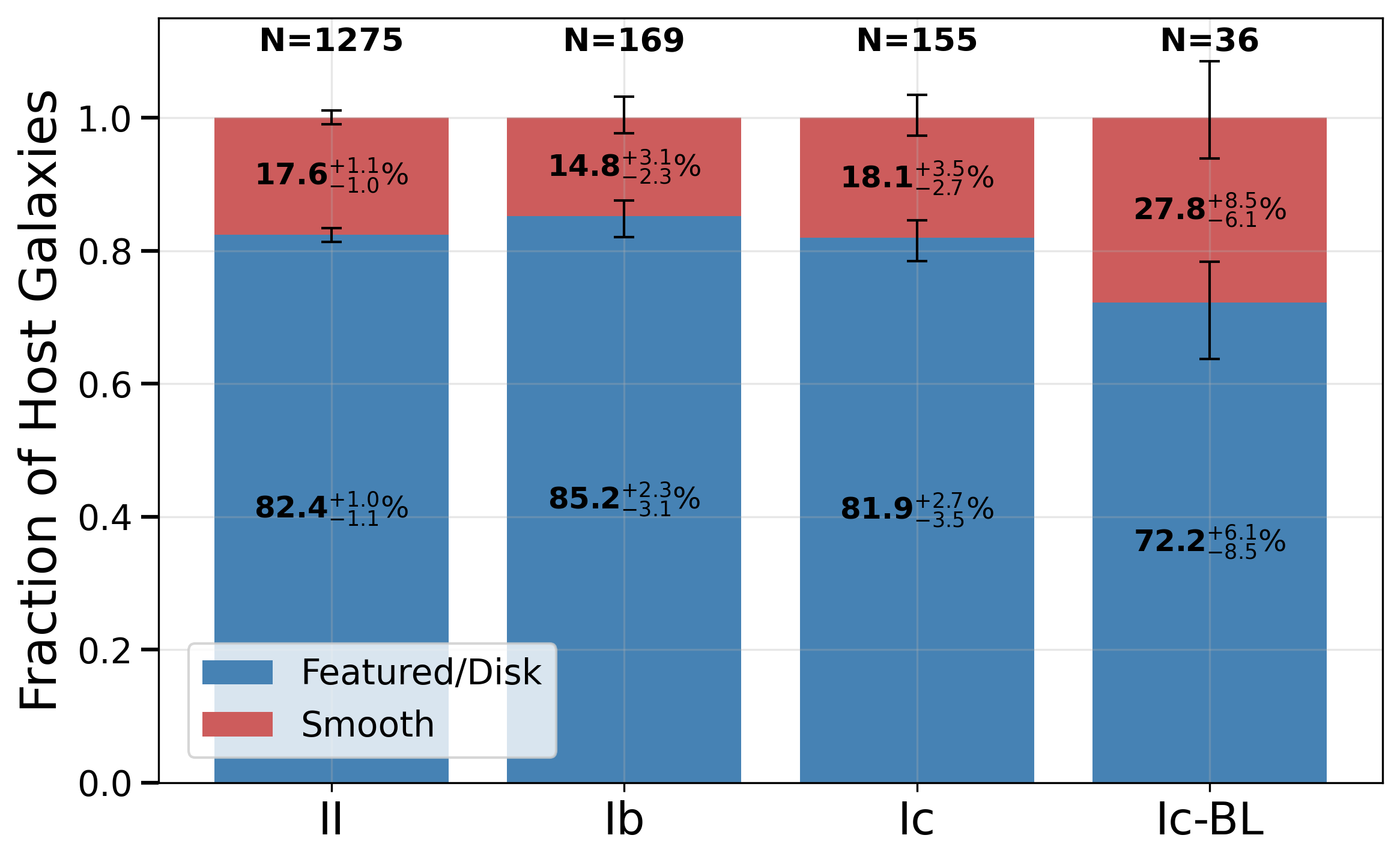}
\caption{Stacked histogram displaying the proportion of featured vs. smooth host galaxies (blue and red, respectively) obtained by aggregating Galaxy Zoo DESI vote fractions \citep{2023MNRAS.526.4768W}. Proportions are shown for the hosts galaxies of different CC SNe subtypes (II, Ib, Ic, and Ic-BL, left to right). This plot was generated using all CC SNe-host pairs retained in the volume-limited sample. The histogram shows no notable differences between the smooth/featured proportions associated with type II, Ib, Ic, and Ic-BL SNe host galaxies. Together, the data suggests that host morphology plays no significant role in regulating the distribution of CC SNe.
}
\label{fig:15}
\end{figure*}

We also compare the `featured' and `smooth' fractions of the host galaxies of the different types of CC SNe, which includes Type II, Ib, Ic, and, notably, Ic-BL. As a subclass of type Ic SNe, Ic-BL SNe tend to be characterized by very high ejecta velocities, which produce spectral absorption features that are much broader than other type Ic SNe \citep{2016ApJ...832..108M}. These properties also link Ic-BL SNe with the occurrence of GRBs, which may be produced by the relativistic jets that proceed the core-collapse of a massive star \citep{1993ApJ...405..273W, 2003Natur.423..847H, 2003ApJ...591L..17S}. In Figure~\ref{fig:15}, we do not observe statistically significant differences in the wider environmental preferences of the CC subclasses. While the Ic-BL featured fraction appears to differ slightly from the featured fractions of other CC subclasses, these differences are equal to or less than $\sigma = 1.87$ significant, and most likely due to low Ic-BL counts rather than any true differences in preferred morphology. While past studies have suggested that Ic-BL SNe might occur more frequently in massive, blue, star-forming host environments compared to other CC subtypes \citep{2012ApJ...759..107K, 2014ApJ...789...23K}, we do not observe any evidence of this in Figure~\ref{fig:15} or throughout subsequent analysis. That being said, further analysis of additional morphologies was limited by the low sample size of the Ic-BL class and the voting thresholds required to progress through the Galaxy Zoo decision tree (see Section~\ref{sec:2.1}). These criteria further reduced the number of galaxies available at each node, thereby limiting the statistical significance of produced results. More research conducted with larger samples of Ic-BL SNe might help elucidate if this subclass of SNe shows any true morphological preferences compared to other CC subtypes. As discussed in Section~\ref{sec:4.1}, it may ultimately be the case that differences in host galaxy morphology play no significant role in shaping the distribution of progenitor stars or their final explosions within and between CC subclasses. 

\section{Host Morphology of type II SNe Subclasses}
\label{app:C}

\begin{figure*}[t]
\centering
\includegraphics[width=0.6\textwidth]{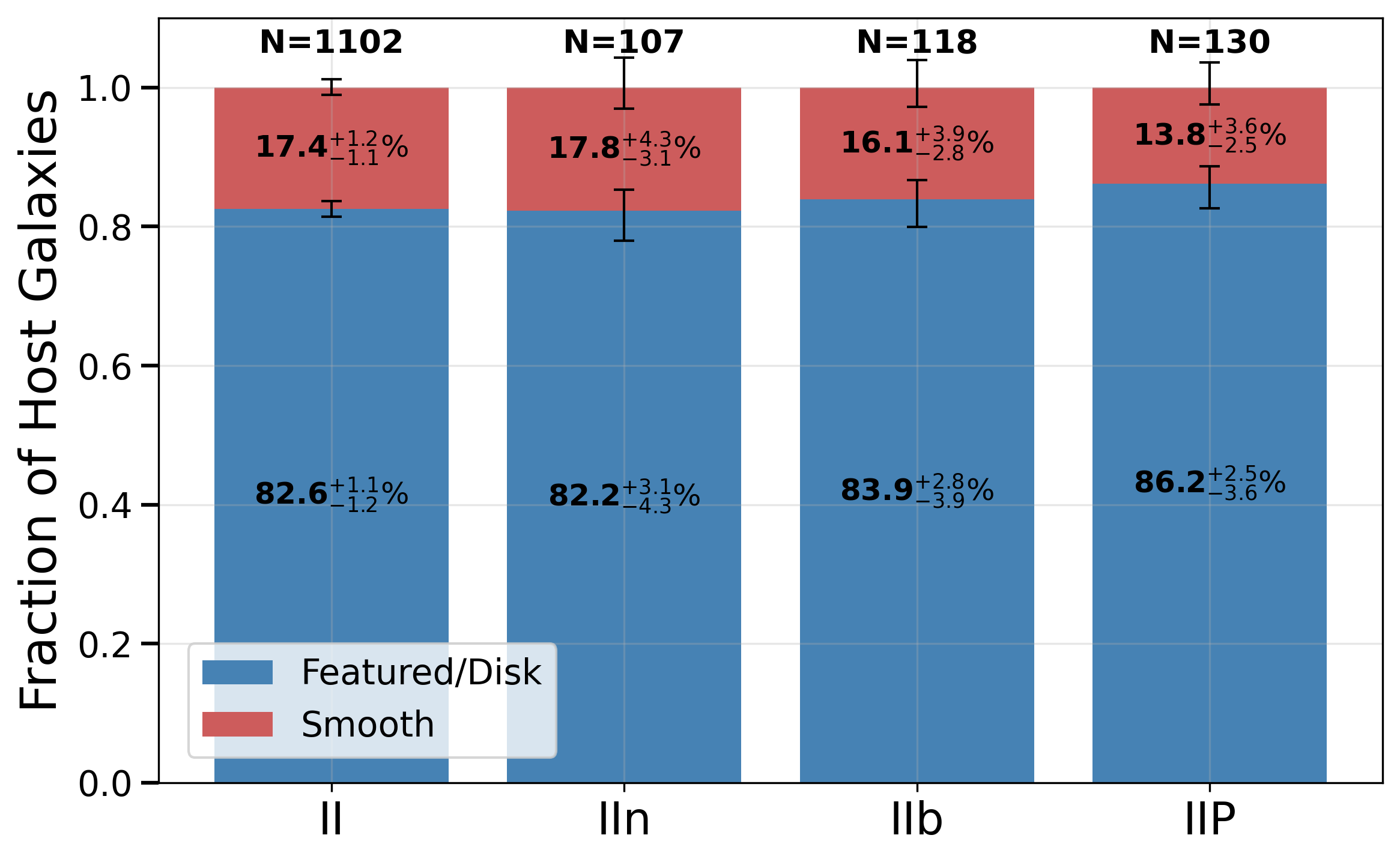}
\caption{Stacked histogram displaying the proportion of featured vs. smooth host galaxies (blue and red, respectively) obtained by aggregating Galaxy Zoo DESI vote fractions \citep{2023MNRAS.526.4768W}. Proportions are shown for the hosts galaxies of different type II SNe subtypes (II, IIn, IIb, and IIP, left to right). This plot was generated using all type II SNe-host pairs retained in the volume-limited sample. The histogram shows no notable differences between the smooth/featured proportions of galaxies hosting type II SNe. Together, these results indicate that host galaxy morphology likely plays no significant role in regulating the distribution of type II SNe.
}
\label{fig:16}
\end{figure*}

We also consider differences in host galaxy morphology with respect to the type II subclasses these galaxies host, which includes types II, IIn, IIb, and IIP. In contrast in general type II SNe, type IIP SNe are characterized by hydrogen-rich progenitors and plateaued light curves, while type IIn SNe exhibit narrow Balmer emission lines, and Type IIb events tend to undergo pre-explosion envelope stripping, and thus display spectral features similar to Type Ib SNe  \citep{2017hsn..book..195G, 2023A&C....4400715D}. Despite these distinctions, we note no statistically significant differences between the featured and smooth fractions across the host galaxies of type II SNe subclasses in Figure~\ref{fig:16}. While previous work has suggested that specific type II subclasses do show distinct environmental preferences to one another in terms of local SFR, host galaxy stellar mass, and metallicity \citep{2012MNRAS.424.1372A, Hakobyan_2014, 2024MNRAS.533.3517Q}, these preferences are not made apparent when type II SNe distributions are considered through the lens of galaxy morphology. However, similar to the results presented in Appendix~\ref{app:B}, further analysis of additional morphologies was not pursued due to the limited sample sizes of type II subclasses and the voting thresholds required to progress through the Galaxy Zoo decision tree (see Section~\ref{sec:2.1}). Once again, analysis conducted with larger samples of type II subclasses might help determine if host galaxy morphology plays any role in biasing the distribution of select type II subtypes within and between their host galaxies. 

\bibliographystyle{aasjournalv7}  
\bibliography{Bibtex}             

\end{document}